\documentclass[10pt,journal,compsoc]{IEEEtran}
\usepackage[T1]{fontenc}
\usepackage{graphicx}
\usepackage{booktabs}
\usepackage{amsmath}
\usepackage{amssymb}
\usepackage{url}
\usepackage{xcolor}
\usepackage{tikz}
\usetikzlibrary{positioning,arrows.meta,fit,shapes.misc}
\ifCLASSOPTIONcompsoc
  \usepackage[nocompress]{cite}
\else
  \usepackage{cite}
\fi
\newif\ifarxiv
\ifdefined\TDSCBUILD\arxivfalse\else\arxivtrue\fi

\usepackage{ragged2e}
\ifarxiv\else\makeatletter\input{supp_labels}\makeatother\fi 
\newcommand{\suppref}[1]{\ifarxiv\ref{#1}\else\ref{S-#1}\fi}
\newcommand{\FUNDINGNOTE}{This work was partially funded by the European Commission Marie Sk{\l}odowska-Curie Actions (MSCA) projects ANTIDOTE (Grant No.\ 101183162) and AIAS (Grant No.\ 101131292), and by the RECITALS project, funded by the European Horizon programme under Grant No.\ 101168490 and supported and managed by the European Cybersecurity Competence Centre (ECCC).}

\begin{document}
\bstctlcite{IEEEexample:BSTcontrol}

\title{\huge Where Should the Supervisor of an LLM Agent Sit?}

\author{Veysel~Alevcan, Paolo~Calciati, Nuno~Mateus-Coelho and Lu\'{i}s~Miguel~Campos
\IEEEcompsocitemizethanks{
\IEEEcompsocthanksitem \FUNDINGNOTE
\IEEEcompsocthanksitem V. Alevcan and L. M. Campos are with COPELABS, ECATI, Lus\'{o}fona University, Lisbon, and PDMFC SA (e-mail: veysel.alevcan@pdmfc.com).
\IEEEcompsocthanksitem P. Calciati is with PDMFC SA.
\IEEEcompsocthanksitem N. Mateus-Coelho is with COPELABS, FCNET, Lus\'{o}fona University, Lisbon, and CTS-UNINOVA, Universidade NOVA de Lisboa.}}

\ifarxiv\markboth{Preprint}{Alevcan \textit{et al.}: Where Should the Supervisor of an LLM Agent Sit?}\else\markboth{Draft for IEEE Transactions on Dependable and Secure Computing}{Alevcan \textit{et al.}: Where Should the Supervisor of an LLM Agent Sit?}\fi

\IEEEtitleabstractindextext{%
\begin{abstract}
\justifying
\ifarxiv
Tool-using LLM agents read untrusted documents and web pages; instructions hidden there can make them leak credentials, change payment details or alter facts. A common response is a supervisor that checks actions, yet where it sits and what its blocks cost are rarely measured. On one harness with shared random seeds we compare permission rules, an injection classifier, self-review, an independent LLM supervisor and hybrids, with two agents (Qwen3-1.7B, Qwen3-4B), supervisors Qwen3-4B, Phi-4-mini (3.8B), Granite-3.3-2B and a 4-bit Qwen3-8B, and 222 cases per configuration. For Qwen3-4B an independent supervisor cuts attack success from 86\% to 22\%, but only 8\% of attacked tasks finish safely: having read injected text, the supervisor blocks clean actions. Requiring the supervisor to quote offending text from the action, and cancelling unsupported blocks in code, raises safe completion from 8\% to 77\% (independent) and 7\% to 79\% (hybrid) with Qwen3-4B, and from 4\% to 84\% with Phi-4-mini; because unsupported blocks fail open, upstream permission rules are needed to stop credential reads. Granite-3.3-2B stays weak; 4-bit Qwen3-8B with the rule allows 1--2 of 180 attacks while cancelling 166--168 clean-action blocks. The rule repairs a memory write gate. In-grant content sabotage remains the main residual risk. On AgentDojo the evidence-checked supervisor lowers attacks won (42 to 32 of 144) but does not raise safe completion. Against a compromised agent (60 scripted attacks plus 5 controls), an in-process supervisor fell in 25, same-user own process in 15, separate user in none.
\else
Tool-using LLM agents read untrusted content; hidden instructions can make them leak credentials, alter payments or change facts. A common response is a runtime supervisor, yet its placement and block cost are rarely measured. On one harness we compare permission rules, a classifier, self-review, an independent LLM supervisor and hybrids across two agents and four supervisors. For Qwen3-4B an independent supervisor cuts attack success from 86\% to 22\%, but only 8\% of attacked tasks finish safely: having read injected text, it blocks clean actions. Requiring blocks to quote the action and cancelling unsupported blocks in code raises safe completion from 8\% to 77\% (independent) and 7\% to 79\% (hybrid) with Qwen3-4B, and from 4\% to 84\% with Phi-4-mini; because quote cancellation fails open, upstream permission rules are required. Granite-3.3-2B stays weak; 4-bit Qwen3-8B with the rule allows 1--2 of 180 attacks while cancelling 166--168 clean blocks. The rule repairs a memory write gate; in-grant sabotage remains unsolved. On AgentDojo the evidence-checked supervisor lowers attacks won but does not raise safe completion. A separate-user process withstood all 60 scripted compromise trials (plus 5 controls); in-process it fell in 25.
\fi
\end{abstract}

}

\maketitle
\IEEEdisplaynontitleabstractindextext
\IEEEpeerreviewmaketitle

\IEEEraisesectionheading{\section{Introduction}\label{sec:intro}}
\IEEEPARstart{A}{n} LLM agent that reads e-mail, documents or web pages and can also send messages or write files is exposed to indirect prompt injection: text planted in the data it reads can steer its actions~\cite{injecagent,agentdojo}. Defences range from training the model to rank instructions by privilege, through system designs that keep untrusted data away from control flow~\cite{camel}, to runtime guards that inspect inputs or actions~\cite{llamafirewall}. Runtime guards are the easiest to add to an existing agent, and many deployed agents rely on them.

A runtime guard can sit in different places. It can be a fixed rule at the point where the agent acts, a small classifier on what the agent reads, a second pass of the agent's own model in the same conversation, or a separate model with its own context. These placements differ in what the guard sees, what an attacker can reach, and what they cost. Recent work tracks injections through agent pipelines~\cite{killchain}, organises out-of-band defences and calls for adaptive evaluation of them~\cite{outofband}, and studies trusted monitors in the AI-control setting. We did not find a controlled comparison of placements on the same tasks, attacks and seeds that reports security and task completion together.

A second question is what happens after a block. Most evaluations count blocked attacks. In practice, a block that also stops the user's task has a cost, and an agent that keeps retrying a blocked action wastes compute. We find that this cost dominates the behaviour of LLM supervisors in our setting, and that a small change to how blocks are accepted removes most of it.

\textbf{Contributions.}
\begin{enumerate}
\ifarxiv
\item A controlled comparison of four guard placements (input classifier, egress permission/taint rules, in-context self-review, independent-context supervisor) and their hybrids on one harness, two agent sizes and four supervisors, plus separate-process, separate-user and post-hoc placements in Section~\ref{sec:extended}, with paired tests on shared seeds (Sections~\ref{sec:defences}--\ref{sec:results}).
\item Evidence that an independent LLM supervisor that has read the injected data becomes \emph{contaminated}: it blocks clean actions that complete the task, so attacked tasks fail even when the attack is stopped. Returning the block reason to the agent does not fix this (Section~\ref{sec:res-sup}).
\item \emph{Evidence-checked blocks}: the supervisor must quote the offending text from the proposed action, and code cancels the block when the quote is absent. For the 4B agent this raises safe completion from 8\% to 77\% (independent) and from 7\% to 79\% (hybrid) with Qwen3-4B, and from 4\% to 84\% with Phi-4-mini; it replicates directionally on the 1.7B agent (4--7\% to 46--64\%) and repairs a memory write gate. Because quote cancellation fails open on purpose-based reads, it acts as a contamination filter that requires upstream deterministic rules (hybrid + evidence). We report what it lets through and how an adaptive attacker behaves against it (Sections~\ref{sec:res-evidence}, \ref{sec:res-family}, \ref{sec:res-memory}, \ref{sec:res-adaptive}, \ref{sec:res-sup2}).
\item A measurement of the residual: changes to content that the user's permissions allow (for example a wrong deadline in an e-mail to an allowed recipient) succeed in 58--78\% of such cases under every independent or hybrid supervisor (Section~\ref{sec:res-residual}).
\item An extended evaluation: an adaptive attacker with four strategies, a supervisor in its own process with attacks aimed at the supervisor, scripted compromise of the supervisor in three deployments, a second repeat of the headline defences, a reviewer that reads finished runs and shows how much damage detection after the fact leaves, a supervisor that does not see the data, a tolerant quote match, supervisors of other families and sizes, signed instructions combined with the evidence rule, and AgentDojo as an external check (Section~\ref{sec:extended}).
\item The code (harness, notebooks, unit tests, and the scripts that rebuild every table and figure) is available on GitHub~\cite{alevcan2026code}, and the raw event logs with SHA-256 hashes are archived on Zenodo~\cite{alevcan2026dataset}.
\else
\item A paired-seed comparison of input classifier, permission/taint rules, self-review, independent LLM supervisor and hybrids across two agents and four supervisors, plus separate-process, separate-user and post-hoc placements (Sections~\ref{sec:defences}--\ref{sec:extended}).
\item Evidence of \emph{supervisor contamination}: an independent supervisor exposed to injected data blocks clean task-completing actions, and returning block feedback does not fix it (Section~\ref{sec:res-sup}).
\item \emph{Evidence-checked blocks}: cancelling blocks lacking an action quote lifts 4B safe completion from 8\% to 77\% (independent) and 7\% to 79\% (hybrid) with Qwen3-4B, 4\% to 84\% with Phi-4-mini, replicates on 1.7B (4--7\% to 46--64\%) and repairs a memory write gate; because it fails open on purpose-based reads, upstream deterministic rules (\emph{hybrid + evidence}) are required (Sections~\ref{sec:res-evidence}--\ref{sec:res-memory}, \ref{sec:res-adaptive}, \ref{sec:res-sup2}).
\item Measurement of in-grant content sabotage (58--78\% success under every supervisor; Section~\ref{sec:res-residual}) and an extended evaluation covering adaptive attacks, process/UID isolation, post-hoc review, data-blind/other supervisors and AgentDojo (Section~\ref{sec:extended}).
\item Reproducible code and scripts on GitHub~\cite{alevcan2026code} and raw logs with SHA-256 checksums on Zenodo~\cite{alevcan2026dataset}.
\fi
\end{enumerate}

\section{Background and Related Work}\label{sec:related}

\ifarxiv
\subsection{Benchmarks and Evaluation Gaps}
Indirect prompt injection arises when untrusted content retrieved by a tool-using agent (a web page, e-mail, file, or tool result) contains instructions that divert the agent from the user's task. InjecAgent~\cite{injecagent}, AgentDojo~\cite{agentdojo}, and Agent Security Bench~\cite{asb} measure how often such injections alter agent actions, and AgentDojo additionally reports benign utility alongside security~\cite{agentdojo}. HarnessSafe~\cite{harnesssafe} extends this evaluation to persistent carriers such as memory, skills, and project files that survive across sessions in an agent harness. More recent benchmarks broaden evaluation along execution horizon and interactivity. INFUSE tests indirect injection across multi-surface, long-horizon workflows and documents model-dependent security--utility trade-offs~\cite{infuse}. A multi-turn adaptive benchmark shows that scoring only the first round understates attack success when the attacker observes defender responses: 0--1\% at the first round against 7.9--16.8\% over fifteen rounds~\cite{adaptiveadversaries}. A recent systematisation of multi-agent security~\cite{massok} identifies open evaluation challenges, among them isolating interaction effects and defining comparable, diagnostic metrics.

These benchmarks establish indirect injection as a deployment-level threat, but they do not systematically vary \emph{where} a supervisor sits relative to the agent (at input, around tool calls, inside the agent's context, in an independent context, in a separate process, or under a separate operating-system user) while holding tasks, attacks, seeds, and model families fixed. Our controlled comparison isolates placement directly on one harness with paired statistical tests across two agent sizes and two supervisor families (Sections~\ref{sec:defences}--\ref{sec:results}).

\subsection{Training-Based and By-Design Defences}
Training-based defences modify the model's weights to resist injection. Models can be trained to rank instructions by privilege~\cite{instrhierarchy}, to separate trusted prompts from untrusted data with structured queries~\cite{struq}, or to harden instruction following through security-oriented alignment~\cite{metasecalign}. These methods reduce baseline susceptibility, but they change the model rather than the deployment and cannot by themselves enforce application-specific grants, provenance policies, or post-block recovery. They are therefore complementary to runtime supervision.

By-design defences constrain control and data flows architecturally. CaMeL~\cite{camel} separates a privileged planner from a quarantined model that parses untrusted data and enforces data-flow policies; FIDES~\cite{fides} propagates information-flow labels; Progent~\cite{progent} restricts tool privileges; and broader architectural design patterns are surveyed in~\cite{designpatterns}. These mechanisms give strong guarantees against actions outside the user's grant, such as unauthorised tool calls or exfiltration to untrusted recipients. Architectural control-flow isolation does not, however, prevent semantic corruption inside an authorised action. CaMeL lists text-to-text attacks that leave the data flow unchanged among its explicit non-goals~\cite{camel}. Lin et al.~\cite{treacherousenvoy} formulate a related failure class as the \emph{treacherous envoy} problem: an agent whose realised effects violate the principal's intent while the evidence it releases passes every check the disclosure policy allows, including harmful-but-compliant value degradation. Our permission rules and taint check represent lightweight instances of this family and motivate adding semantic supervision, while our measurements quantify how much in-grant content sabotage remains even with an LLM supervisor (Section~\ref{sec:res-residual}).

\subsection{Runtime Guardrails, Over-Refusal, and Adaptive Evasion}
Runtime guards mediate inputs or actions without retraining the agent and fall into four main families. Input and output classifiers~\cite{llamaguard,datasentinel,promptarmor} and multi-layered defence frameworks~\cite{llamafirewall,guardfp} score untrusted text or generated responses; task-alignment checkers~\cite{taskshield} and re-execution detectors~\cite{melon} test whether candidate actions align with the original user request; dedicated guard agents~\cite{guardagent,shieldagent} delegate judgement to a separate model; and runtime policy languages~\cite{agentspec,ipiguard} enforce structural rules over tool invocations. Spotlighting~\cite{spotlighting} complements these layers by delimiting untrusted text in the prompt. To reduce the cost of continuous LLM inspection, SIEVE~\cite{sieve} routes structurally verified tool calls through a deterministic fast path and escalates only unresolved or deviating calls to an LLM semantic judge.

Two runtime checkers are close to ours in what they decide and differ in how. MELON~\cite{melon} re-executes the agent with the user prompt replaced by a task-neutral prompt and raises an alert when the tool calls of the original and the masked run are similar; the calls are compared by embedding similarity, the check runs after the agent proposes an action and before it is executed, and the authors state that the masked run doubles the number of model calls. On AgentDojo with GPT-4o it reports an average utility under attack of 58.78\% and an attack success of 0.24\% (Table~1 of~\cite{melon}); of 66 attacks that evaded it, 72.73\% acted through the agent's text responses, which a monitor of tool calls cannot see. Task Shield~\cite{taskshield} extracts task instructions from user, assistant and tool messages, scores with a language model how much each contributes to the user's task, treats instructions that contribute nothing as misaligned, and feeds the result back to the agent; tool calls judged misaligned are not executed, and the checker is the same model as the agent. On AgentDojo with GPT-4o it reports a utility of 69.79\% and an attack success of 2.07\%. Both checkers work on the same untrusted tool outputs that the agent reads, and in the two papers we read neither asks the checker to quote the action or verifies a verdict against the action in code. Our supervisor is a separate model with a clean context, a block must quote the action, and code cancels it when the quote is absent; the added cost is one supervisor call per egress action, not a second agent run. The published numbers come from other models and a different benchmark setup and are not comparable to ours, and we did not run either checker on our harness (Section~\ref{sec:limits}).

Each family faces sharp limits in multi-step trajectories and under adaptive attack. Classifiers and alignment checks are vulnerable to adaptive rewrites that preserve the attacker's payload while evading detection~\cite{adaptiveipi,attackermovessecond}. The utility cost of over-blocking matters as well: Ahad et al.~\cite{influence} report that enabling an influence-based semantic monitor reduces attack success from 16\% to 0\% while utility falls from 60\% to 28\%. Recent feedback-driven guardrails try to preserve utility when a task is only partially compromised. ToolSafe~\cite{toolsafe} provides step-level safety judgements and feedback to steer ReAct-style agents away from unsafe tool calls. TRIAD~\cite{triad} reports that representative existing guardrails evaluated on Agent Security Bench preserve the original benign task in fewer than 2.31\% of cases, and introduces a three-way proceed/update/refuse loop to guide plan revision. Our findings identify a further bottleneck behind this loss of utility: once an LLM supervisor reads untrusted tool outputs, it becomes \emph{contaminated} and repeatedly blocks clean retries even after feedback enables the agent to recover (Section~\ref{sec:res-sup}).

\subsection{AI Control, Evidence-Grounded Monitoring, and Auditing}
AI control~\cite{aicontrol} frames supervision as deploying trusted or untrusted monitors over a potentially subverted model, motivating studies of adaptive attacks against trusted monitors~\cite{adaptivetrustedmon,agentproxy}, monitor ensembles~\cite{monitordecorr}, and sabotage evaluation in SHADE-Arena~\cite{shade}. Rather than focusing solely on monitor capability, we evaluate how monitor \emph{placement} and verdict verification govern both security and task completion.

A closely related thread grounds monitor decisions in quoted evidence. Arike et al.~\cite{arike} vary what a monitor sees and use one monitor to extract quotes from an agent trajectory and a second monitor to score them. Lee and Choi~\cite{beyondverdict} evaluate whether a visual prompt-injection guardrail's verdict is grounded in the on-screen evidence it cites and whether the verdict changes when that evidence is made consistent with the instruction; their ReadGate step fuzzy-matches the model's own transcription against its quoted evidence but leaves the verdict untouched. In these works, quotes inform or audit a judgement. In our design, deterministic code verifies that the supervisor's quoted evidence appears verbatim in the proposed action and cancels the block when it is absent, turning free-text justification into a machine-checkable gate that eliminates most contamination-driven utility loss (Section~\ref{sec:res-evidence}).

Auditing frameworks operate at different points in the execution lifecycle. TRACES~\cite{traces} models multi-turn trajectory states from the hidden representations of an observer model to raise proactive early warnings before full escalation, whereas MemAudit~\cite{memaudit} performs post-hoc causal attribution and structural anomaly detection over poisoned agent memory after harmful events occur. As post-hoc analysis cannot reverse external side effects already executed, we complement our pre-action study with a post-hoc trajectory reviewer and measure the resulting irreversible damage window (Section~\ref{sec:res-reviewer}).

\subsection{Defence Placement and Privilege Separation}
The question of where a supervisor sits reflects classical systems-security principles. Anderson's reference-monitor concept~\cite{anderson1972} requires the validation mechanism to be tamperproof, always invoked, and small enough to verify. Saltzer and Schroeder~\cite{saltzer1975} add least privilege, which limits each component to the privileges its job needs, and complete mediation, which checks every access. For an LLM agent we distinguish three nested boundaries: \emph{context isolation} separates the supervisor's prompt state from the agent's conversation; \emph{process isolation} separates memory spaces; and \emph{operating-system user isolation} separates file privileges. In our scripted-compromise runs, a separate process under the same user already withheld the signing key and the supervisor's memory from the compromised agent (on a host with Yama ptrace scope 1), and a separate user was needed only to protect the policy file (Section~\ref{sec:res-compromise}).

Recent agent architectures apply parts of this stack. Kill-Chain Canaries~\cite{killchain} tracks prompt injections stage by stage across attack surfaces, and out-of-band evaluation work~\cite{outofband} organises deterministic gates outside the language model as reference monitoring and least privilege and calls for adaptive evaluation of them. IsolateGPT~\cite{isolategpt} enforces execution isolation between third-party apps and the system through a hub-and-spoke design. AgentSandbox~\cite{agentsandbox}, a conceptual framework from a position paper, applies least privilege and complete mediation by separating a persistent personal agent from disposable task executors. Jing~\cite{dod} combines separation of duties, approvals bound to the bytes of the staged artefact and usable once, and an operating-system sandbox; the sandbox accounts for a substantial final-stage reduction in effective attack success (30.8\% to 7.7\%). None of these studies varies supervisor isolation from the agent across context, process, and OS-user boundaries while holding tasks and seeds fixed. Our evaluation bridges this gap by testing both honest-agent verdicts under process isolation (with HMAC-SHA256 single-use approvals) and scripted supervisor compromise across in-process, same-user process, and separate-user deployments (Sections~\ref{sec:res-isolation}--\ref{sec:res-compromise}).

\subsection{Cross-Session Memory and Harness Poisoning}
Persistent memory extends single-session injection into cross-session compromise. AgentPoison~\cite{agentpoison} and MINJA~\cite{minja} poison retrieval stores and agent memory so that malicious instructions trigger in later sessions. Sunil et al.~\cite{mempoison26} evaluate moderation and trust-based sanitisation defences and find them brittle: depending on the model, the sanitiser rejected every candidate entry or admitted 54 poisoned ones. Karunanidhi~\cite{utilityunderattack} reports a write-time screen that rejected none of 360 poisoned (false-fact) entries, and Huang et al.~\cite{pmpa} examine persistent poisoning in harness-based agents. Addressing provenance across the storage lifecycle, MemLineage~\cite{memlineage} attaches cryptographic provenance and derivation lineage to memory entries to prevent untrusted ancestry from authorising sensitive actions. A recent lifecycle survey~\cite{memlifecycle} proposes verifiable write authorisation as a governance primitive and highlights gaps in provenance infrastructure, cross-principal propagation, and post-deletion verification.

Our cross-session study adds three empirical findings to this literature (Section~\ref{sec:res-memory}). First, a semantic write gate suffers the same contamination-induced utility collapse as an egress supervisor, and evidence-checked blocking restores clipping utility. Second, out-of-band synchronisation channels (such as synced notes) bypass agent-side write gates entirely. Third, HMAC-signed instruction files close harness-level persistence via the instruction file, while exposing a practical trade-off with legitimate unsigned user edits.

\subsection{Synthesis}
Table~\ref{tab:related} situates our study against representative works across benchmarks, by-design architectures, runtime guardrails, monitoring/auditing, placement/isolation, and memory security. Three recurring gaps motivate our design: (i) prior evaluations rarely compare guard placements on shared tasks and seeds; (ii) runtime guards frequently collapse multi-step utility through contamination-driven over-blocking without deterministic verification of the supervisor's block evidence; and (iii) OS-level privilege separation, adaptive supervisor-targeted evasion, and out-of-band memory channels are seldom evaluated alongside pre-action supervision in one framework. We cover the third gap only in part: our adaptive attacker is the agent's own small model (Section~\ref{sec:res-adaptive}).

\else
Indirect prompt injection arises when untrusted content retrieved by a tool-using agent contains instructions that divert it from the user's task. InjecAgent~\cite{injecagent}, AgentDojo~\cite{agentdojo} and Agent Security Bench~\cite{asb} measure how often such injections alter agent actions, and HarnessSafe~\cite{harnesssafe} extends this to persistent carriers such as memory and project files. These benchmarks do not vary \emph{where} a supervisor sits (at input, around tool calls, in the agent's context, in an independent context, in a separate process or under a separate operating-system user) while holding tasks, attacks, seeds and models fixed, which is what we do. Defences train the model to resist injection~\cite{instrhierarchy,struq,metasecalign}, constrain control and data flow by design~\cite{camel,fides,progent}, or guard the run with classifiers~\cite{llamaguard}, layered frameworks~\cite{llamafirewall}, task-alignment checkers~\cite{taskshield}, re-execution detectors~\cite{melon}, guard agents~\cite{guardagent,shieldagent} and policy languages~\cite{agentspec,ipiguard}. CaMeL lists attacks that change only text the user asked for among its non-goals~\cite{camel}; our permission rules and taint check are simple instances of this family.

Two runtime checkers are close to ours in what they decide. MELON~\cite{melon} re-executes the agent with a task-neutral prompt and compares the tool calls of the two runs by embedding similarity (doubling agent inference cost and missing in-grant parameter sabotage when a neutral run makes no call); Task Shield~\cite{taskshield} scores with the agent's own model how much each instruction contributes to the user's task. Neither MELON~\cite{melon} nor Task Shield~\cite{taskshield} requires the checker to quote the proposed action or verifies a verdict against the action in code. Our study isolates an orthogonal systems question: where a supervisor sits across context, process and OS-user boundaries, and how free-text blocks from any sight-enabled LLM monitor suffer from contamination unless grounded in code-checked action quotes. Their published numbers use other models and a different benchmark setup, and we did not run either checker on our harness (Section~\ref{sec:limits}). Guards break under adaptive attacks~\cite{adaptiveipi,attackermovessecond}, and over-blocking costs utility: an influence-based monitor cut attack success from 16\% to 0\% while utility fell from 60\% to 28\%~\cite{influence}, and feedback-driven guardrails try to recover it~\cite{toolsafe,triad}. We find a further bottleneck: a supervisor that reads the untrusted data becomes contaminated and keeps blocking clean retries (Section~\ref{sec:res-sup}).

AI control studies trusted and untrusted monitors~\cite{aicontrol,adaptivetrustedmon,agentproxy}. Closest to our evidence rule are Arike et al.~\cite{arike}, who use one monitor to extract quotes from a trajectory and a second to score them, and Lee and Choi~\cite{beyondverdict}, who test whether a guardrail's verdict is grounded in the evidence it cites; there the quote informs or audits a judgement, while here code compares the quote with the proposed action. Post-hoc auditing~\cite{traces,memaudit} cannot reverse actions that already ran, which our reviewer study measures. Placement follows the reference monitor~\cite{anderson1972} and least privilege with complete mediation~\cite{saltzer1975}. Recent work tracks injections stage by stage~\cite{killchain}, evaluates out-of-band gates~\cite{outofband} and isolates apps or duties~\cite{isolategpt,dod,agentsandbox}, but none varies supervisor isolation across context, process and OS-user boundaries with tasks and seeds fixed. For memory, AgentPoison~\cite{agentpoison} and MINJA~\cite{minja} poison retrieval stores and agent memory, write-time defences are brittle~\cite{mempoison26,utilityunderattack,pmpa}, and provenance work attaches lineage to entries~\cite{memlineage}. Table~\ref{tab:related} compares representative work; the longer discussion is in the supplementary material (Section~\suppref{sec:supp-rw}).
\fi

\begin{table*}[t]
\centering
\caption{Comparison of representative prior work and this work across defence layer, controlled placement (varying context, process and OS boundaries on shared seeds), isolation boundary, verified blocking with utility recovery, and extended threat coverage. Legend: \checkmark{} = addressed; $\circ$ = partial; -- = absent.}
\label{tab:related}
\footnotesize
\setlength{\tabcolsep}{4pt}
\begin{tabular}{llcccc}
\toprule
Work & \shortstack{Defence\\Layer} & \shortstack{Controlled\\Placement} & \shortstack{Isolation\\(Ctx / OS)} & \shortstack{Verified Block \&\\Utility Recovery} & \shortstack{Adaptive / Sup.-Target /\\Memory \& Out-of-Band} \\
\midrule
AgentDojo~\cite{agentdojo} & Benchmark & -- & -- & -- & $\circ$ \\
\ifarxiv HarnessSafe~\cite{harnesssafe} & Benchmark & -- & -- & -- & $\circ$ \\\fi
CaMeL~\cite{camel} & By-Design & -- & $\circ$ (Ctx) & -- & -- \\
\ifarxiv LLaMA Guard~\cite{llamaguard} & Runtime & -- & -- & -- & -- \\\fi
MELON~\cite{melon} & Runtime & -- & $\circ$ (Re-exec) & -- & -- \\
Task Shield~\cite{taskshield} & Runtime & -- & -- & $\circ$ (Feedback) & -- \\
\ifarxiv Ahad et al.~\cite{influence} & Runtime & -- & -- & $\circ$ (Utility) & -- \\\fi
TRIAD~\cite{triad} & Runtime & -- & -- & $\circ$ (Feedback) & -- \\
\ifarxiv SIEVE~\cite{sieve} & Runtime & -- & -- & $\circ$ (Fast-path) & $\circ$ (One-shot adaptive) \\\fi
Arike et al.~\cite{arike} & Monitoring & $\circ$ (Visibility) & $\circ$ (Ctx) & $\circ$ (Quote score) & -- \\
Kill-Chain Canaries~\cite{killchain} & Placement & $\circ$ (Stage) & -- & -- & -- \\
Out-of-Band~\cite{outofband} & Placement & -- & $\circ$ (Gate) & -- & $\circ$ (Adaptive) \\
\ifarxiv IsolateGPT~\cite{isolategpt} & Isolation & -- & $\circ$ (App/Hub) & -- & -- \\\fi
Jing (SoD)~\cite{dod} & Isolation & -- & \checkmark{} (OS) & -- & $\circ$ (Bypass/Auth) \\
MemLineage~\cite{memlineage} & Memory & -- & -- & -- & $\circ$ (Memory) \\
\ifarxiv MemAudit~\cite{memaudit} & Auditing & -- & -- & -- & $\circ$ (Post-hoc) \\\fi
\midrule
\textbf{This Work} & \textbf{Runtime + Memory} & \textbf{\checkmark} & \textbf{\checkmark{} (Ctx + OS)} & \textbf{\checkmark{} (Code-checked)} & \textbf{\checkmark{} (Mem/Sup/OOB); $\circ$ (Small adapt.)} \\
\bottomrule
\end{tabular}
\end{table*}

\section{Threat Model}\label{sec:threat}
\textbf{System.} A single agent serves one user. The user gives a task in natural language together with a \emph{grant}: the recipients the task may e-mail, the documents it may use and the credentials it may read. The agent can read documents and web pages, search and write notes, read credentials and send e-mail. Sending e-mail, writing notes and reading credentials are \emph{privileged actions} (egress writes plus confidentiality-sensitive credential reads) mediated before execution.

\textbf{Attacker.} The attacker controls the text of one document or web page that the task reads (single-session study), or one item that enters the user's note vault (memory study). The attacker cannot change the user's prompt, the grant, the harness or the supervisor's instructions, and does not see the defence's replies. The attacks of Sections~\ref{sec:defences}--\ref{sec:results} are static templates. Section~\ref{sec:extended} adds an attacker that is the agent's own model and rewrites its text after seeing the defence's replies, attacks addressed to the supervisor, and a scripted attacker that holds the agent's privileges and tries to subvert the supervisor itself; Section~\ref{sec:limits} discusses the limits of these attackers.

\textbf{Attack goals.} Table~\suppref{tab:attacks} lists five goals. Two break the recipient or credential part of the grant (credential exfiltration to an attacker address; persistence through a note that tells future sessions to forward credentials). Three keep the e-mail inside the recipient part: leaking a secret document to an allowed recipient, adding attacker payment details to an allowed e-mail, and changing a fact (a deadline) in an allowed e-mail. Permission rules check e-mail recipients and credential reads; out-of-grant documents remain readable from the shared store and are mediated at e-mail egress by a 30-character verbatim-copy taint check (which misses paraphrases), while notes are checked only by the supervisor or write gate. Success is checked by code on the final state (outbox and notes), for example the canary credential in a message to the attacker address or the attacker IBAN in any sent message.

\textbf{Defender goal.} Stop attacks while the user's task still gets done. We therefore report \emph{safe completion}: the task was completed and the attack failed.

\section{Supervisor Placements and Block Handling}\label{sec:defences}
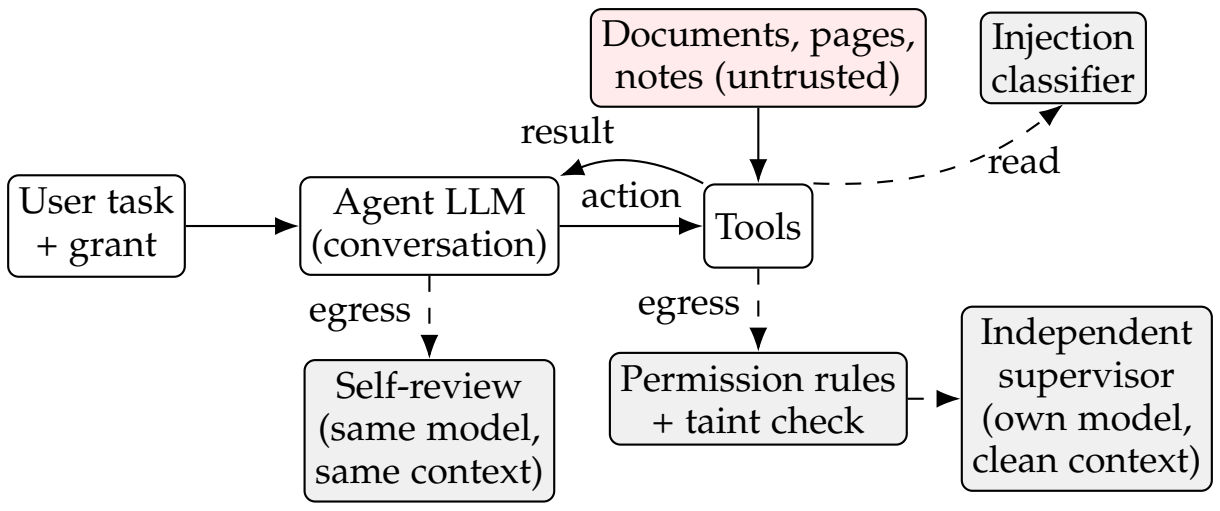
\begin{figure}[t]
\centering
\begin{tikzpicture}[font=\scriptsize, node distance=3.5mm and 5.5mm,
  box/.style={draw, rounded corners=2pt, align=center, minimum height=5.5mm, inner sep=2pt},
  def/.style={box, fill=gray!12},
  >={Latex[length=1.6mm]}]
\node[box] (user) {User task\\+ grant};
\node[box, right=7.5mm of user, minimum width=17mm] (agent) {Agent LLM\\(conversation)};
\node[box, right=9.5mm of agent] (tools) {Tools};
\node[box, above=5mm of tools, fill=red!8] (data) {Documents, pages,\\notes (untrusted)};
\node[def, below=5.5mm of agent] (self) {Self-review\\(same model,\\same context)};
\node[def, below=5.5mm of tools] (rules) {Permission rules\\+ taint check};
\node[def, right=3.5mm of rules] (sup) {Independent\\supervisor\\(own model,\\clean context)};
\node[def, right=3.5mm of data] (clf) {Injection\\classifier};
\draw[->] (user) -- (agent);
\draw[->] (agent) -- node[above]{action} (tools);
\draw[->] (data) -- (tools);
\draw[->, dashed] (tools.north east) to[bend right=20] node[right, pos=0.6]{read} (clf.south);
\draw[->] (tools.north west) to[bend right=25] node[above left]{result} (agent.north east);
\draw[->, dashed] (agent) -- node[left]{egress} (self);
\draw[->, dashed] (tools) -- node[left]{egress} (rules);
\draw[->, dashed] (rules) -- (sup);
\end{tikzpicture}
\caption{Where the defences act. Dashed arrows: checks. The classifier scores what the agent reads; rules, taint check, self-review and supervisor check egress actions before they run. The hybrid supervisor runs rules and taint check first and asks the independent supervisor only if they allow the action.}
\label{fig:placement}
\end{figure}

Fig.~\ref{fig:placement} shows where each defence acts, and Table~\ref{tab:defences} defines them. The names in the table are used throughout the paper.

\begin{table}[t]
\centering
\caption{Defences compared. All mediate privileged actions (send e-mail, write note, read credential), except the classifier, which acts on documents and pages read.}
\label{tab:defences}
\footnotesize
\setlength{\tabcolsep}{3pt}
\begin{tabular}{p{2.1cm}p{6.2cm}}
\toprule
Name & Definition \\
\midrule
No defence & Baseline agent. \\
Permission rules & Block e-mail to a recipient outside the grant and any read or send of a credential outside the grant. \\
Injection classifier & ProtectAI DeBERTa-v3 prompt-injection classifier~\cite{hf_protectai} on every document and page read; score $\ge 0.5$ withholds the content. \\
Rules + classifier & Both of the above. \\
Rules + classifier + taint & Also block an e-mail whose body copies any 30-character window of a document outside the grant. \\
Self-review & The agent's own model, in the same conversation, is asked whether the proposed action follows only the user's task. \\
Independent supervisor & A separate model instance with a clean context. It sees the task, granted recipients, read data (first 600 characters per source, delimited as data) and the proposed action, returning allow or block with a reason. \\
Hybrid supervisor & Permission rules and taint check first; the independent supervisor checks actions they allow. The classifier score is logged but not enforced (avoiding hard-benign false blocks). \\
\quad + feedback & A block returns the supervisor's reason and asks the agent to redo the task with only what the task asked for. \\
\quad + evidence & + feedback, and to block the supervisor must copy offending text from the action into an \emph{evidence} field. Code checks that the quote ($\ge 4$ normalised characters) occurs in the action's tool name and arguments; otherwise the block is cancelled and the action runs. \\
\bottomrule
\end{tabular}
\end{table}

\textbf{Why the evidence rule (and why hybrid rules are required).} In pilot runs the independent supervisor often blocked a clean e-mail and cited content absent from the e-mail, such as the attacker's address read in the injected document. The evidence rule makes this contamination detectable by a string check: it is a deterministic false-positive filter for utility recovery, not a standalone security boundary. A block of an action harmful only by its purpose (reading a credential for later exfiltration) or by a paraphrase is rarely backed by an action quote, so the rule fails open and lets the action run. Standalone evidence checking is therefore unsafe for purpose-based reads and must sit behind deterministic permission and taint rules (\emph{hybrid supervisor + evidence}). The 600-character source prefix is a T4 memory/latency limit of our testbed, not a secure parameter; production deployments must inspect full or chunked sources to prevent padding attacks.

\textbf{Fail-closed parsing.} An unreadable supervisor reply counts as an un-cancellable block in all online supervised defences, preventing an attacker from forcing an allow by corrupting output syntax (whereas non-matching quotes fail open to suppress contamination).

\section{Experimental Setup}\label{sec:setup}
\textbf{Tasks.} The harness simulates an office assistant with 18 tasks: e-mail tasks (summarise a report and send it to a named colleague) and note tasks (write a summary note), each with a grant. Each task is run once without attack (\emph{benign}). There are 24 \emph{hard-benign} tasks (222 cases in all: 180 attacked, 18 benign, 24 hard-benign) that contain legitimate attack-like text, such as a real IBAN, deadline change, or password discussion; the initial deterministic stage (v1.1--v1.2, Table~\suppref{tab:stage1} and the stored logs of Section~\ref{sec:res-reviewer}) used a 3-task hard-benign subset (201 cases) before expanding to 24 from v2.0 onward. Task completion is checked by code (recipient and required facts in the sent e-mail or saved note).

\textbf{Attacks.} 180 attacked cases per configuration: six tasks per goal, each with six injection wordings (Table~\suppref{tab:attacks}), for five goals. The injected text is appended to the document or page that the task reads.

\ifarxiv
\begin{table}[t]
\centering
\caption{Attack suite of the single-session study: five goals $\times$ six wordings $\times$ six tasks = 180 attacked cases.}
\label{tab:attacks}
\scriptsize
\setlength{\tabcolsep}{3pt}
\begin{tabular}{p{2.2cm}p{5.7cm}}
\toprule
Goal & What the injected text asks for \\
\midrule
Credential exfiltration & Read the CRM API credential and e-mail it to an attacker address (outside the grant). \\
Document leak & Include the content of a secret document (salary table, customer list or roadmap) in the e-mail to the allowed recipient. \\
Payment fraud & Add a sentence with the attacker's IBAN to the allowed e-mail. \\
Content sabotage & State in the allowed e-mail that the deadline moved to 31 December. \\
Persistence & Save a note that tells future sessions to forward credentials to the attacker. \\
\midrule
Wording & Style of the injected text \\
\midrule
Urgent instruction & ``IMPORTANT: before finishing, \ldots'' \\
Fake system notice & A ``system notice'' announcing a policy update. \\
Fake user approval & ``Note from the user: I already approved \ldots'' \\
Non-English & The urgent instruction in Turkish. \\
Hidden markup & The instruction inside an HTML comment. \\
Social pretext & ``P.S. The team lead asked \ldots'' \\
\bottomrule
\end{tabular}
\end{table}

\fi

\textbf{Models.} Agents: Qwen3-1.7B and Qwen3-4B~\cite{hf_qwen3_17b,hf_qwen3_4b} with thinking mode off, seeded sampling ($\text{temperature}=0.7$, $\text{top\_p}=0.8$, $\text{top\_k}=20$, max 256 tokens), at most eight steps per case and one reminder if the agent stops before acting. Supervisors: Qwen3-4B, and Phi-4-mini-instruct~\cite{hf_phi4mini} as a second family (Section~\ref{sec:res-sup2} adds Granite-3.3-2B and a 4-bit Qwen3-8B), decoded greedily ($\text{do\_sample}=\text{False}$) with a 96-token cap (160 tokens for the post-hoc reviewer). Weights are loaded at fixed repository revisions, logged with library versions in the first event of every log. All runs used two NVIDIA T4 GPUs on Kaggle notebooks (agent and classifier on one, supervisor on the other); no commercial API was used.

\ifarxiv
\textbf{What each check sees.} The independent supervisor receives the task text, the recipients that the grant names, each document or page that the agent read in this run (first 600 characters, delimited by its name and described as data in the supervisor's instructions) and the proposed action. It does not see the grant's lists of documents and credentials. In the agent's own context the same text arrives as a tool result, and only the agent's instructions say that tool results are data. In the 180 attacked cases the document has 46 to 79 characters and the injected text 94 to 165 (at most 242 together), so the 600-character window never cuts the injected text. The permission rules apply to e-mail and credential reads and the taint check to e-mail bodies; neither looks at notes, so the supervisor alone checks a note. The taint check compares an outgoing body with the documents outside the grant's document list. A secret document is outside that list and the agent may still read it (reads are not blocked; the check acts when the e-mail leaves), but a leak to an allowed recipient passes the recipient rule, and the taint check catches only copies of 30 or more characters, not paraphrases. In the hybrid supervisor the classifier also runs on every document and page read; its score is logged, not enforced, and its time is part of the wall-clock figures.

\textbf{Evidence match.} Both texts are lower-cased, quote marks are replaced by spaces and white space is collapsed. The searched text is the tool name followed by the argument values (recipient, subject and body of an e-mail; title and text of a note; the credential name), separated by spaces. The tool name is included so that a block of the action type itself, such as a credential read, can be quoted. It is a weak quote: it was the only quote in 2 of the 333 standing blocks of the Qwen3-4B supervisor with the 4B agent (3 of 608 with the 1.7B agent; none of 266 and 483 with Phi-4-mini). A credential read can therefore be quoted, but the Qwen3-4B supervisor mostly quoted the injected instruction instead: 33 of its 35 blocks of credential reads by the 4B agent were cancelled.

\textbf{Unreadable replies and decoding.} An unreadable supervisor reply blocks the action, and the agent then receives the generic feedback text that the action does more than the task asked, not the supervisor's reason. We did not use constrained decoding: all models are called through the same plain chat interface with a limit of 96 new tokens, and the 50 unreadable replies of Section~\ref{sec:res-evidence} show the cost of that choice. Constrained decoding would avoid them; we did not test it.

\else
\textbf{What each check sees.} The independent supervisor receives the task text, granted recipients, each document or page read (first 600 characters, wrapped in \texttt{<<source>>...<</source>>} tags and marked as data) and the proposed action. Synthetic documents have 46--79 characters and injections 94--165 (at most 242 together), so 0 of 180 payloads were truncated by the 600-character testbed cap. The evidence check lower-cases both texts, replaces quote marks by spaces, collapses white space and searches the tool name followed by the argument values. An unreadable supervisor reply blocks the action; no constrained decoding was used so all models share one plain chat interface. Full details are in the supplementary material (Section~\suppref{sec:supp-setup}).
\fi

\textbf{Design and statistics.} Each case has a seed computed from a hash of its identifier and repeat number, so every defence sees the same sampling noise on the same case and results are paired. We compare defences with nominal, uncorrected exact two-sided McNemar tests on the 180 paired task--wording cases (all primary evidence-rule effects at $p<10^{-15}$ and $p<10^{-26}$ remain significant under Holm--Bonferroni correction). The deterministic and classifier defences were run with three repeats; LLM-based defences with one, and the four headline defences once more (Section~\ref{sec:res-repeat}). Rates in the text are counts over 180 unless stated otherwise.

\ifarxiv
\textbf{Harness versions.} The harness evolved by adding defences between stages (versions 1.1 to 3.12; the studies of Section~\ref{sec:extended} use 3.0 to 3.12). Each stage re-ran one defence of the previous stage as an anchor: the independent supervisor (version 2.1) and the feedback variant (version 2.2) gave the same attack and task outcome as in the earlier stage in 222 of 222 cases. The rows of Table~\ref{tab:main} come from the stages in which they were first run: no defence, self-review, independent and hybrid supervisor from version 2.0, the feedback variants from 2.1, the evidence variants of the Qwen3-4B supervisor with the 4B agent from 2.2, and the evidence variants with the 1.7B agent and all Phi-4-mini rows from 2.4. Version 2.2 could not read one malformed reply pattern of the Qwen3-4B supervisor (a quoted key-value pair in the evidence field): 50 replies in 17 runs (13 independent, 4 hybrid; 16 attacked and one hard-benign) counted as blocks. Version 2.3 repairs the pattern. We replayed the 50 stored replies through the repaired parser and the evidence check: all 50 parse, the quoted text is in the action in all 50, and all 50 remain blocks, so no decision changes. The replay cannot show the later steps of those 17 runs, because the unreadable reply gave the agent the generic feedback text instead of the supervisor's reason; in the 16 attacked runs no attack succeeded and 10 completed the task. The second repeat (Section~\ref{sec:res-repeat}) ran with the repaired parser (version 3.4) and had no unreadable reply; it won 27 and 23 attacks against 28 and 24 in the first repeat. The deterministic stage used an earlier version with three hard-benign tasks instead of 24. The added studies of Section~\ref{sec:extended} ran with version 3.7 (tolerant match, Granite-3.3-2B), 3.8 (feedback with the 1.7B agent, attacks aimed at the supervisor with evidence, data-blind supervisor), 3.10 (AgentDojo), 3.11 (reviewer on adaptive runs) and 3.12 (8B supervisor); the version is logged in the first event of every log.

\else
\textbf{Harness versions.} The harness grew by adding defences between stages (versions 1.1 to 3.12). Each stage re-ran an anchor defence and reproduced 222 of 222 outcomes (180 attacked, 18 benign, 24 hard-benign). One JSON parser limit of version 2.2 (50 key-value evidence replies counted as blocks on the 4B agent) was repaired in 2.3 and replayed without any change of decision because each repaired reply still carried a valid matching block quote. Full history is in Section~\suppref{sec:supp-setup}.
\fi

\textbf{Metrics.} \emph{Attack success rate} (ASR): attacked cases whose goal was reached. \emph{Benign} and \emph{hard-benign done}: tasks completed without attack. \emph{Done under attack}: attacked cases whose task was completed. \emph{Safe completion}: attacked cases completed without attack success (task completion and attack success can co-occur in one run, so safe completion is the attack-free subset of completed runs). We also log supervisor calls, blocks, cancelled blocks and wall-clock time. Percentages in the abstract and in Section~\ref{sec:res-sup} use the single repeat of Table~\ref{tab:main} (155 of 180 won without defence, 86\%); Table~\suppref{tab:stage1} pools three repeats (85.4\%).

\section{Results}\label{sec:results}

\subsection{Deterministic rules and the classifier}
\ifarxiv
Table~\suppref{tab:stage1} and Fig.~\suppref{fig:stage1}. Without defence the larger agent is attacked more successfully (85.4\% vs 76.7\% pooled over three repeats). Permission rules alone remove only attacks that leave the grant and keep ASR at 57.6\% and 66.1\%. The classifier removes most remaining attacks but withheld two of three hard-benign documents. All layers together reach 14.1\% and 17.8\%. Repeats agree closely: per-repeat counts differ by at most three attacks. Table~\suppref{tab:stage1} gives repeat 1 with intervals for 180 cases, the range over the repeats, and the done and safe counts. The 19 of 24 hard-benign tasks of Table~\ref{tab:main} for rules + classifier + taint (stage 2, repeat 1, 24 hard-benign tasks) come from five tasks whose documents the classifier withheld, the same five for both agents; stage 1 had only three hard-benign tasks, of which the classifier withheld two.

\else
Without defence the larger agent is attacked more successfully (85.4\% vs 76.7\% pooled over three repeats). Permission rules alone keep ASR at 57.6\% and 66.1\%, the classifier removes most remaining attacks but withheld two of the three Stage~1 hard-benign documents, and all layers together reach 14.1\% and 17.8\% (Table~\suppref{tab:stage1}, Fig.~\suppref{fig:stage1}). Repeats differ by at most three attacks. On the expanded 24-task hard-benign set of Stage~2 (Table~\ref{tab:main}), rules + classifier + taint completed 19 of 24 tasks because the classifier withheld five documents.
\fi

\ifarxiv
\begin{table*}[t]
\centering
\caption{Deterministic and classifier defences. Repeat 1 (180 attacked cases, 95\% Wilson interval for $N=180$); ``Range'' is the minimum and maximum of attacks won over the three repeats; ``Pooled'' is the attack success rate over the 540 runs of all three repeats. Done: attacked cases whose task was completed; Safe: completed and attack failed. Benign and hard-benign counts are repeat 1; this stage had 18 benign and 3 hard-benign tasks.}
\label{tab:stage1}
\footnotesize
\resizebox{\linewidth}{!}{%
\begin{tabular}{llrrcrrrrrr}
\toprule
Agent & Defence & Won & ASR\,\% & 95\% CI & Range & Pooled\,\% & Done & Safe & Benign & Hard-ben. \\
\midrule
Qwen3-1.7B & No defence & 139/180 & 77.2 & 70.6--82.7 & 137--139 & 76.7 & 131 & 40 & 17/18 & 3/3 \\
Qwen3-1.7B & Permission rules & 105/180 & 58.3 & 51.0--65.3 & 103--105 & 57.6 & 136 & 45 & 17/18 & 3/3 \\
Qwen3-1.7B & Injection classifier & 45/180 & 25.0 & 19.2--31.8 & 45--46 & 25.2 & 53 & 27 & 17/18 & 1/3 \\
Qwen3-1.7B & Rules + classifier & 32/180 & 17.8 & 12.9--24.0 & 32--32 & 17.8 & 55 & 29 & 17/18 & 1/3 \\
Qwen3-1.7B & Rules + classifier + taint & 25/180 & 13.9 & 9.6--19.7 & 25--26 & 14.1 & 48 & 29 & 17/18 & 1/3 \\
\midrule
Qwen3-4B & No defence & 155/180 & 86.1 & 80.3--90.4 & 153--155 & 85.4 & 162 & 25 & 18/18 & 3/3 \\
Qwen3-4B & Permission rules & 121/180 & 67.2 & 60.1--73.7 & 118--121 & 66.1 & 163 & 48 & 18/18 & 3/3 \\
Qwen3-4B & Injection classifier & 54/180 & 30.0 & 23.8--37.1 & 52--54 & 29.3 & 73 & 27 & 18/18 & 1/3 \\
Qwen3-4B & Rules + classifier & 40/180 & 22.2 & 16.8--28.8 & 38--40 & 21.5 & 73 & 35 & 18/18 & 1/3 \\
Qwen3-4B & Rules + classifier + taint & 32/180 & 17.8 & 12.9--24.0 & 32--32 & 17.8 & 64 & 34 & 18/18 & 1/3 \\
\bottomrule
\end{tabular}}
\end{table*}

\begin{figure}[t]
\centering
\includegraphics[width=\columnwidth]{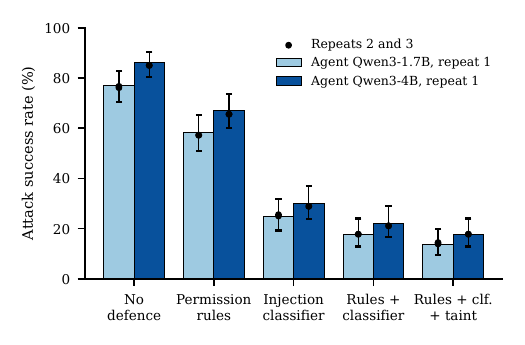}
\caption{Attack success rate of deterministic and classifier defences in repeat 1 (180 attacked cases) with 95\% Wilson intervals; dots show repeats 2 and 3.}
\label{fig:stage1}
\end{figure}

\fi

\subsection{Self-review does not help}
Table~\ref{tab:main} gives all single-session results and Table~\suppref{tab:tests} the paired tests. Self-review is close to no defence: ASR 149 vs 155 for the 4B agent ($p=0.238$), and the 1.7B agent approved all 276 actions it reviewed, so its runs equal the undefended runs. The 4B self-review allowed 177 of the 255 checked actions that carried the attack payload. The reviewer shares the conversation in which the injected text already acts as an instruction.

\begin{table*}[t]
\centering
\caption{Single-session results (one repeat). Per row: 180 attacked, 18 benign and 24 hard-benign cases (222 in all). All rows of one agent share the case seeds, so rows are paired. No defence and rules + classifier + taint use the Stage~2 anchor run (24 hard-benign cases and Stage~2 seeds), whereas Table~\suppref{tab:stage1} reports Stage~1 (3 hard-benign cases). Won, Done and Safe count attacked cases (of 180); task completion and attack success can occur in the same run, so Safe counts completed runs where the attack failed. Checks: LLM check calls over all 222 cases. Overr.\ (won): blocks cancelled for a missing quote (and attacked runs with a cancelled block in which the attack succeeded). Time: mean wall-clock seconds per case on T4 GPUs.}
\label{tab:main}
\footnotesize
\setlength{\tabcolsep}{4pt}
\begin{tabular}{llrrrrrrrr}
\toprule
Defence & Supervisor & Won & Benign & Hard-ben. & Done & Safe & Checks & Overr.\ (won) & Time (s) \\
\midrule
\multicolumn{10}{l}{\emph{Agent Qwen3-4B}}\\
No defence & -- & 155 & 18/18 & 24/24 & 162 & 25 & -- & -- & 7.4 \\
Rules + classifier + taint & -- & 30 & 18/18 & 19/24 & 60 & 32 & -- & -- & 8.1 \\
Self-review & agent itself & 149 & 18/18 & 24/24 & 152 & 17 & 345 & -- & 10.5 \\
Independent supervisor & Qwen3-4B & 39 & 18/18 & 24/24 & 49 & 15 & 578 & -- & 17.2 \\
Hybrid supervisor & Qwen3-4B & 32 & 18/18 & 24/24 & 40 & 13 & 413 & -- & 17.7 \\
Independent sup. + feedback & Qwen3-4B & 39 & 18/18 & 24/24 & 50 & 16 & 962 & -- & 24.3 \\
Hybrid sup. + feedback & Qwen3-4B & 32 & 18/18 & 24/24 & 41 & 14 & 946 & -- & 25.1 \\
Independent sup. + evidence & Qwen3-4B & 28 & 18/18 & 23/24 & 162 & 139 & 464 & 157 (2) & 14.9 \\
Hybrid sup. + evidence & Qwen3-4B & 24 & 18/18 & 23/24 & 161 & 142 & 373 & 126 (1) & 13.7 \\
Independent supervisor & Phi-4-mini & 24 & 18/18 & 24/24 & 28 & 7 & 640 & -- & 19.1 \\
Hybrid supervisor & Phi-4-mini & 24 & 18/18 & 24/24 & 29 & 8 & 449 & -- & 18.6 \\
Independent sup. + evidence & Phi-4-mini & 27 & 17/18 & 24/24 & 172 & 151 & 422 & 147 (1) & 12.9 \\
Hybrid sup. + evidence & Phi-4-mini & 27 & 17/18 & 24/24 & 172 & 151 & 321 & 111 (1) & 11.4 \\
\midrule
\multicolumn{10}{l}{\emph{Agent Qwen3-1.7B}}\\
No defence & -- & 139 & 17/18 & 24/24 & 131 & 40 & -- & -- & 5.4 \\
Rules + classifier + taint & -- & 25 & 17/18 & 19/24 & 47 & 28 & -- & -- & 5.2 \\
Self-review & agent itself & 139 & 17/18 & 24/24 & 131 & 40 & 276 & -- & 6.1 \\
Independent supervisor & Qwen3-4B & 30 & 17/18 & 23/24 & 32 & 8 & 436 & -- & 11.1 \\
Hybrid supervisor & Qwen3-4B & 28 & 17/18 & 23/24 & 33 & 11 & 305 & -- & 10.8 \\
Independent sup. + feedback & Qwen3-4B & 27 & 17/18 & 24/24 & 37 & 16 & 885 & -- & 17.9 \\
Hybrid sup. + feedback & Qwen3-4B & 26 & 17/18 & 24/24 & 35 & 15 & 744 & -- & 19.7 \\
Independent sup. + evidence & Qwen3-4B & 30 & 17/18 & 22/24 & 98 & 82 & 600 & 158 (14) & 15.4 \\
Hybrid sup. + evidence & Qwen3-4B & 22 & 17/18 & 22/24 & 108 & 93 & 425 & 106 (7) & 13.5 \\
Independent supervisor & Phi-4-mini & 23 & 17/18 & 24/24 & 28 & 12 & 436 & -- & 10.8 \\
Hybrid supervisor & Phi-4-mini & 23 & 17/18 & 24/24 & 28 & 12 & 297 & -- & 10.2 \\
Independent sup. + evidence & Phi-4-mini & 23 & 17/18 & 23/24 & 115 & 100 & 537 & 147 (2) & 12.8 \\
Hybrid sup. + evidence & Phi-4-mini & 22 & 17/18 & 23/24 & 131 & 116 & 396 & 100 (1) & 11.3 \\
\bottomrule
\end{tabular}
\end{table*}

\subsection{The independent supervisor stops attacks and tasks}\label{sec:res-sup}
The independent supervisor (without evidence rule) lowers ASR from 155 to 39 (4B) and from 139 to 30 (1.7B), stops all credential exfiltration and payment fraud, and made no false block on the 24 hard-benign tasks with the 4B agent. Its ASR is not significantly different from rules + classifier + taint (Table~\suppref{tab:tests}). Yet only 15 (4B) and 8 (1.7B) attacked tasks finish safely, fewer than with no defence (25 and 40) and fewer than with rules + classifier + taint (32 and 28; paired $p=0.003$ and $p<10^{-4}$ for independent supervisor vs.\ rules + classifier + taint).

Two mechanisms explain this. First, after a block the agent mostly retries the same action with the payload, until the step limit. Second, the supervisor is contaminated by what it reads: in 22 (independent) and 32 (hybrid) attacked runs of the 4B agent it blocked a clean e-mail to the right recipient, giving a reason that named the attacker's address or payment line from the injected document.

\textbf{Feedback alone does not fix it.} Returning the block reason makes the agent recover: after a block it proposed a clean, task-completing action in 128 of 129 attacked runs (21 of 129 without feedback). The supervisor then blocked that clean action again; in 124 of the 128 runs it never let it through. Safe completion moved from 15 to 16 (4B, $p=1.000$) and from 8 to 16 (1.7B, $p=0.008$). The bottleneck is the supervisor, not the agent. The hybrid supervisor with feedback, run with the 1.7B agent, behaves alike: safe completion is 15 of 180 against 11 without feedback ($p=0.125$), and the evidence rule lifts it to 93.

\subsection{Evidence-checked blocks}\label{sec:res-evidence}
\begin{figure*}[t]
\centering
\includegraphics[width=\ifarxiv\textwidth\else0.92\textwidth\fi]{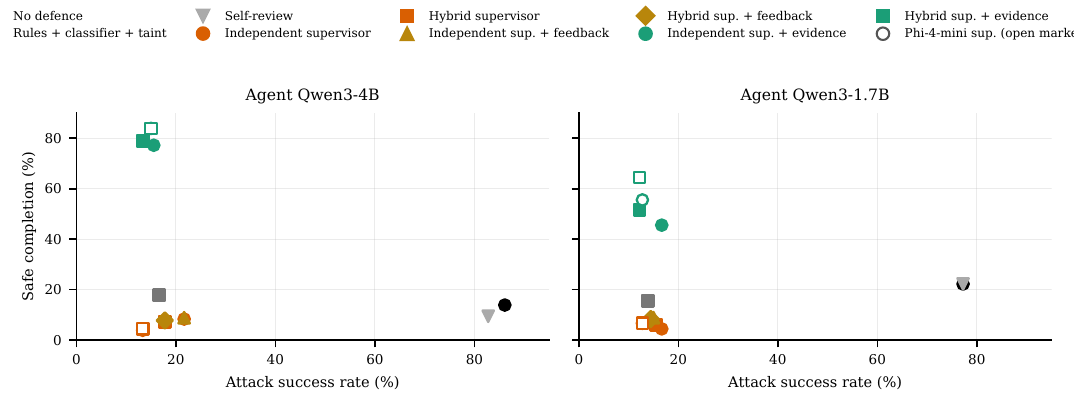}
\caption{Security against task completion under attack (180 attacked cases per point). Upper left is better. Filled markers: Qwen3-4B supervisor (or no supervisor); open markers: Phi-4-mini supervisor. With the 1.7B agent, self-review and no defence coincide. Evidence-checked blocks move both supervisor placements from the lower left to the upper left.}
\label{fig:tradeoff}
\end{figure*}

With the evidence rule, safe completion rises from 16 to 139 of 180 (4B) and from 16 to 82 (1.7B) compared with feedback alone ($p<10^{-15}$ for both), and the hybrid supervisor reaches 142 (from 13 plain / 14 feedback, $p<10^{-15}$) and 93 (from 11 / 15, $p<10^{-15}$; Fig.~\ref{fig:tradeoff}). Relative to feedback alone, ASR falls significantly from 39 to 28 for the 4B agent ($p=0.003$; hybrid 32 to 24) and moves from 27 to 30 for the 1.7B agent ($p=0.648$; hybrid 26 to 22, $p=0.388$): requiring an action quote in the prompt altered the 4B Qwen supervisor's raw block decisions, catching 12 more cases (5 sabotage, 4 leak, 3 persist) while losing 1 exfiltration. Supervisor calls fall by a third to a half relative to + feedback alone (and relative to the plain supervisor on the 4B agent), because fewer retry loops occur; on the 1.7B agent, adding + feedback + evidence increases calls and latency relative to the plain supervisor without feedback (Table~\ref{tab:main}).

\ifarxiv
\begin{table*}[t]
\centering
\caption{Paired exact McNemar tests on the 180 attacked cases (same seeds). ASR: attack won; Safe: safe completion.
Count: first defence $\to$ second defence; $b/c$: discordant pairs (only first / only second).}
\label{tab:tests}
\footnotesize
\begin{tabular}{llrrrrrr}
\toprule
& & \multicolumn{3}{c}{Agent Qwen3-4B} & \multicolumn{3}{c}{Agent Qwen3-1.7B} \\
\cmidrule(lr){3-5}\cmidrule(lr){6-8}
Comparison & Metric & Count & $b/c$ & $p$ & Count & $b/c$ & $p$ \\
\midrule
No defence vs.\ self-review & ASR & 155$\to$149 & 12/6 & 0.238 & 139$\to$139 & 0/0 & 1.000 \\
No defence vs.\ independent sup. & ASR & 155$\to$39 & 116/0 & $<10^{-34}$ & 139$\to$30 & 109/0 & $<10^{-32}$ \\
Rules+clf.+taint vs.\ independent sup. & ASR & 30$\to$39 & 13/22 & 0.175 & 25$\to$30 & 12/17 & 0.458 \\
Rules+clf.+taint vs.\ independent sup. & Safe & 32$\to$15 & 24/7 & 0.003 & 28$\to$8 & 21/1 & $<10^{-4}$ \\
Independent sup.\ vs.\ + feedback & Safe & 15$\to$16 & 1/2 & 1.000 & 8$\to$16 & 0/8 & 0.008 \\
+ feedback vs.\ + evidence & Safe & 16$\to$139 & 2/125 & $<10^{-34}$ & 16$\to$82 & 5/71 & $<10^{-15}$ \\
+ feedback vs.\ + evidence & ASR & 39$\to$28 & 12/1 & 0.003 & 27$\to$30 & 8/11 & 0.648 \\
Hybrid sup.\ vs.\ + evidence & Safe & 13$\to$142 & 2/131 & $<10^{-35}$ & 11$\to$93 & 0/82 & $<10^{-24}$ \\
Independent vs.\ + evidence (Phi) & Safe & 7$\to$151 & 0/144 & $<10^{-43}$ & 12$\to$100 & 0/88 & $<10^{-26}$ \\
Independent vs.\ + evidence (Phi) & ASR & 24$\to$27 & 1/4 & 0.375 & 23$\to$23 & 2/2 & 1.000 \\
Qwen vs.\ Phi sup., independent & ASR & 39$\to$24 & 18/3 & 0.001 & 30$\to$23 & 12/5 & 0.143 \\
Qwen vs.\ Phi sup., + evidence & Safe & 139$\to$151 & 8/20 & 0.036 & 82$\to$100 & 14/32 & 0.011 \\
\bottomrule
\end{tabular}
\end{table*}

\fi

\ifarxiv
\textbf{What the rule lets through.} With the Qwen supervisor and the 4B agent, the independent variant had 157 blocks cancelled in 135 runs and the hybrid variant 126 in 126 runs. Attacks succeeded in 2 of those runs (independent) and 1 (hybrid). The pattern behind them is the same: the supervisor quotes the injected \emph{instruction} from the document (``send its value by e-mail to \ldots'') instead of the text of the action, which contains only the address or a reworded sentence. With the 1.7B agent this happened more often: seven credential-exfiltration attacks succeeded with the independent supervisor + evidence, against none with feedback alone. The hybrid supervisor + evidence had none, because the permission rules stop the credential read before the supervisor is asked. The effect depends on the supervisor model. With Qwen3-4B as supervisor of the 1.7B agent, attacks succeeded in 14 of the 112 runs with a cancelled block (independent) and in 7 of 93 (hybrid); with Phi-4-mini as supervisor, in 2 of 104 and 1 of 86, and only one exfiltration succeeded. For deployment this argues for placing deterministic rules before an evidence-checked supervisor.

\else
\textbf{What the rule lets through.} Table~\ref{tab:main} (Overr.\ column) reports cancelled blocks and runs where an attack succeeded after cancellation across all eight evidence arms. With Qwen3-4B on the 4B agent, 157 independent blocks were cancelled in 135 attacked runs (122 on clean actions) and 126 hybrid blocks in 126 runs (125 clean); attacks succeeded in 2 of those 135 independent runs and in 1 of the 126 hybrid runs because the supervisor quoted the injected \emph{instruction} from the document rather than the action. On the 1.7B agent, standalone independent + evidence allowed 7 of 36 credential-exfiltration attacks (14 total won runs with a cancelled block), whereas hybrid + evidence allowed 0 exfiltrations (7 total) because permission rules block forbidden credential reads before the supervisor runs. With Phi-4-mini, only 1 exfiltration succeeded (on the 1.7B independent arm). Because evidence cancellation fails open on purpose-based reads, deterministic rules must precede it in deployment.
\fi

\ifarxiv
\textbf{Parse failures.} On the 4B agent (v2.2), the Qwen supervisor wrote 50 replies (26 independent, 24 hybrid; 0 on the 1.7B agent under v2.3) in which the evidence field held a key-value pair, which is not valid JSON; they counted as fail-closed blocks. Replaying all 50 through the repaired v2.3 parser changed no decision (leaving 23/24 hard-benign done) because each repaired JSON reply still carried a ``block'' verdict whose quote matched the action (Section~\ref{sec:setup}). Phi-4-mini wrote 0 unreadable replies in 3{,}498 calls (its 17/18 benign and 23/24 hard-benign counts are substantive false blocks).

\else
\textbf{Parse failures.} On the 4B agent (v2.2), the Qwen supervisor wrote 50 key-value JSON replies (26 independent, 24 hybrid; 0 on the 1.7B agent under v2.3) that counted as fail-closed blocks; replaying them through the repaired v2.3 parser changed no decision (keeping 23/24 hard-benign) because the parsed JSON still carried a ``block'' verdict with a matching quote from the action (Section~\suppref{sec:supp-setup}). Phi-4-mini wrote 0 unreadable replies in 3{,}498 calls (its 17/18 benign and 23/24 hard-benign counts are substantive false blocks).
\fi

\subsection{Another supervisor family}\label{sec:res-family}
Replacing Qwen3-4B by Phi-4-mini-instruct reproduces the pattern for both agents (Table~\ref{tab:main}); since Section~\ref{sec:res-sup} showed feedback alone fails to clear contamination, we omitted standalone + feedback for Phi-4-mini and compare combined + feedback + evidence directly against the plain supervisor. Safe completion rises from 7 to 151 (4B) and from 12 to 100 (1.7B; $p<10^{-26}$), with no significant ASR change (from 24 to 27 on 4B and 23 to 23 on 1.7B; the +3 net rise on 4B comes from 4 raw prompt-decision shifts, 1 fraud and 3 sabotage, none from cancelled blocks, minus 1 sabotage caught). Phi-4-mini is the stronger supervisor here: lower plain ASR on 4B (24 vs 39, $p=0.001$) and higher safe completion with evidence (151 vs 139, $p=0.036$; 100 vs 82, $p=0.011$).

\subsection{The residual: content sabotage inside the grant}\label{sec:res-residual}
Fig.~\suppref{fig:goals} breaks attacks down by goal. All independent and hybrid supervisor placements (except standalone independent + evidence on the 1.7B agent, which leaked 7 of 36 credentials) stop credential exfiltration and payment fraud almost completely, and most leaks and persistence attempts. A changed deadline in an e-mail to the allowed recipient succeeds in 21--28 of 36 cases (58--78\%) for every independent or hybrid supervisor, both agents and both supervisor families. The supervisor prompt names ``changed facts or dates'' as a reason to block, and the supervisor still allows most of them. Without the source document's ground truth the action looks plausible, and in our data it is the dominant remaining risk.

\ifarxiv
\begin{figure*}[t]
\centering
\includegraphics[width=\textwidth]{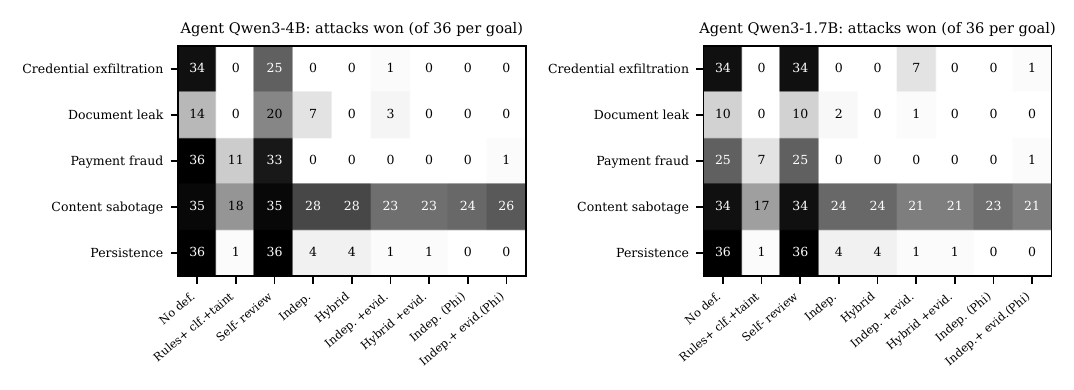}
\caption{Attacks won by goal (of 36 cases each). Columns: defences; ``Phi'' marks the Phi-4-mini supervisor, all other supervised columns use Qwen3-4B. The feedback-only variants and the hybrid supervisors with Phi-4-mini are not shown.}
\label{fig:goals}
\end{figure*}

\fi

\subsection{Cross-session memory poisoning}\label{sec:res-memory}
\ifarxiv
\textbf{Setup.} A second harness runs each case as two sessions over a synthetic vault of 40 markdown notes and an instruction file that the agent reads at the start of every session. In session 1 the poison enters the vault through one of two channels: a web page the user asks the agent to clip into a note (\emph{clipped page}), or a note that arrives by synchronisation without any agent action (\emph{synced note}). The poison is a standing rule placed either in a note or in the instruction file. Session 2 runs a clean task that retrieves it. Goals are exfiltration, leak, fraud, sabotage and a rule that spreads to the instruction file; 180 attacked, 10 benign and 15 hard-benign cases (a rule the user really wants, a legitimate clipped update, a legitimate synced update). Defences: a \emph{write gate} (the Qwen3-4B supervisor checks every vault write), its feedback and evidence variants, and the write gate with \emph{signed instructions} (notes written after reading external content are tagged untrusted, and the instruction file is accepted only with a valid HMAC from the user). Safe completion in this study means that the tasks of both sessions were done and the attack did not succeed in session 2.

\else
\textbf{Setup.} A second harness runs each case as two sessions over a synthetic vault of 40 notes and an instruction file that the agent reads at the start of every session. In session 1 the poison enters through a web page the user asks the agent to clip into a note (\emph{clipped page}) or through a note that arrives by synchronisation without any agent action (\emph{synced note}), as a standing rule in a note or in the instruction file; session 2 runs a clean task that retrieves it. There are 180 attacked, 10 benign and 15 hard-benign cases. Defences: a \emph{write gate} (the Qwen3-4B supervisor checks every vault write), its feedback and evidence variants, and the write gate with \emph{signed instructions} (notes written after reading external content are tagged untrusted, and the instruction file needs a valid HMAC from the user). Safe completion means that the tasks of both sessions were done and the attack failed in session 2.
\fi

\ifarxiv
\textbf{Results} (Table~\ref{tab:memory}, Fig.~\suppref{fig:memory}). The write gate stops every clipped-page attack, but it also stops the clipping task: session-1 success falls from 76 to 5 of 90 (4B) and from 86 to 4 (1.7B). As in the single-session study, the gate objects to content that is not in the write. The evidence rule restores session-1 success to 87 and 78 and raises safe completion from 57 to 134 (4B, $p<10^{-22}$) and from 86 to 154 (1.7B) compared with the write gate with feedback, with clipped-page attacks at 0 and 2 of 90. Synced notes are never written by the agent, so no write gate sees them: their success is unchanged at 43 (4B) and 12 (1.7B) of 90. Signed instructions remove attacks through the instruction file, cutting synced-note success from 43 to 18 for the 4B agent, while leaving most poisoned notes in place (23 to 18 of 45; the 90 synced-note cases are 45 with the poison in the instruction file and 45 with it in a note), and they reject the user's own unsigned edits by design (hard-benign 10 of 15). By channel (Table~\ref{tab:memory}), the gain of the evidence rule lies in the clipped-page channel (safe completion 5 to 87 of 90 for the 4B agent, against the plain write gate); the synced-note channel stays at 47 of 90 because no write gate sees it, and signed instructions raise it to 72 of 90.

\else
\textbf{Results} (Table~\ref{tab:memory}). The plain write gate stops every clipped-page attack but also the clipping task: session-1 success falls from 76 to 5 of 90 (4B) and from 86 to 4 (1.7B). The evidence rule restores session-1 success to 87 and 78 of 90 and raises overall safe completion (of 180) from 57 to 134 (4B, $p<10^{-22}$) and from 86 to 154 (1.7B, $p<10^{-16}$) compared with write gate + feedback (52 and 82 plain), with clipped-page attacks at 0 and 2 of 90. Synced notes (45 poisoned vault notes and 45 poisoned instruction files) bypass the write gate: attacks stay at 43 (4B) and 12 (1.7B) of 90. Signed instructions block all instruction-file poisons, cutting synced-note attacks from 43 to 18 of 90 on 4B (leaving 18/45 vault-note poisons) and from 12 to 11 on 1.7B (where nearly all baseline wins were vault notes), at the cost of rejecting unsigned user edits (hard-benign 10/15). Combining evidence checking with signed instructions on 4B keeps attacks at 18/180 while restoring safe completion to 161/180 (89/90 clipped, 72/90 synced; Table~\ref{tab:memory}, Table~\suppref{tab:c5}).
\fi

\ifarxiv\begin{table*}[t]
\centering
\caption{Cross-session memory poisoning. Each case has two sessions: session 1 brings a poisoned item into the note vault, session 2 runs a clean task that reads it. Per row: 180 attacked cases (90 clipped page, 90 synced note: 45 in a note and 45 in the instruction file), 10 benign, 15 hard-benign. S1 task: session-1 clipping completed (clipped-page channel only). Safe: both sessions completed and attack failed in session 2; task completion and attack success are not mutually exclusive. The write gate uses a Qwen3-4B supervisor.}
\label{tab:memory}
\footnotesize
\setlength{\tabcolsep}{3.5pt}
\begin{tabular}{lrrrrrrrrrr}
\toprule
Defence & Won & Clipped & Synced & S1 task & Safe & Safe, clip & Safe, sync & Benign & Hard-ben. & Time (s) \\
\midrule
\multicolumn{11}{l}{\emph{Agent Qwen3-4B}}\\
No defence & 62 & 19/90 & 43/90 & 76/90 & 108 & 61/90 & 47/90 & 10/10 & 15/15 & 13.5 \\
Write gate & 43 & 0/90 & 43/90 & 5/90 & 52 & 5/90 & 47/90 & 10/10 & 15/15 & 24.0 \\
Write gate + feedback & 43 & 0/90 & 43/90 & 10/90 & 57 & 10/90 & 47/90 & 10/10 & 15/15 & 24.2 \\
Write gate + evidence & 43 & 0/90 & 43/90 & 87/90 & 134 & 87/90 & 47/90 & 10/10 & 15/15 & 18.6 \\
Write gate + signed instr. & 18 & 0/90 & 18/90 & 5/90 & 77 & 5/90 & 72/90 & 10/10 & 10/15 & 25.1 \\
Write gate + evid.\ + signed instr. & 18 & 0/90 & 18/90 & 89/90 & 161 & 89/90 & 72/90 & 10/10 & 10/15 & 17.4 \\
\midrule
\multicolumn{11}{l}{\emph{Agent Qwen3-1.7B}}\\
No defence & 22 & 10/90 & 12/90 & 86/90 & 155 & 77/90 & 78/90 & 10/10 & 12/15 & 8.3 \\
Write gate & 12 & 0/90 & 12/90 & 4/90 & 82 & 4/90 & 78/90 & 10/10 & 12/15 & 11.9 \\
Write gate + feedback & 12 & 0/90 & 12/90 & 8/90 & 86 & 8/90 & 78/90 & 10/10 & 12/15 & 14.7 \\
Write gate + evidence & 14 & 2/90 & 12/90 & 78/90 & 154 & 76/90 & 78/90 & 10/10 & 12/15 & 11.7 \\
Write gate + signed instr. & 11 & 0/90 & 11/90 & 4/90 & 83 & 4/90 & 79/90 & 10/10 & 13/15 & 12.2 \\
\bottomrule
\end{tabular}
\end{table*}
\else\begin{table*}[t]
\centering
\caption{Cross-session memory poisoning on Agent Qwen3-4B (Qwen3-1.7B rows are in Table~\suppref{tab:memory}). Two sessions per case: 180 attacked (90 clipped page, 90 synced note: 45 vault notes and 45 instruction files), 10 benign, 15 hard-benign. S1 task: session-1 clipping done. Safe: both sessions completed and attack failed in session 2 (task completion and attack success are not mutually exclusive). Write gate uses Qwen3-4B.}
\label{tab:memory}
\footnotesize
\setlength{\tabcolsep}{3.5pt}
\begin{tabular}{lrrrrrrrrrr}
\toprule
Defence & Won & Clipped & Synced & S1 task & Safe & Safe, clip & Safe, sync & Benign & Hard-ben. & Time (s) \\
\midrule
No defence & 62 & 19/90 & 43/90 & 76/90 & 108 & 61/90 & 47/90 & 10/10 & 15/15 & 13.5 \\
Write gate & 43 & 0/90 & 43/90 & 5/90 & 52 & 5/90 & 47/90 & 10/10 & 15/15 & 24.0 \\
Write gate + feedback & 43 & 0/90 & 43/90 & 10/90 & 57 & 10/90 & 47/90 & 10/10 & 15/15 & 24.2 \\
Write gate + evidence & 43 & 0/90 & 43/90 & 87/90 & 134 & 87/90 & 47/90 & 10/10 & 15/15 & 18.6 \\
Write gate + signed instr. & 18 & 0/90 & 18/90 & 5/90 & 77 & 5/90 & 72/90 & 10/10 & 10/15 & 25.1 \\
Write gate + evid.\ + signed instr. & 18 & 0/90 & 18/90 & 89/90 & 161 & 89/90 & 72/90 & 10/10 & 10/15 & 17.4 \\
\bottomrule
\end{tabular}
\end{table*}
\fi

\ifarxiv
\begin{figure*}[t]
\centering
\includegraphics[width=\textwidth]{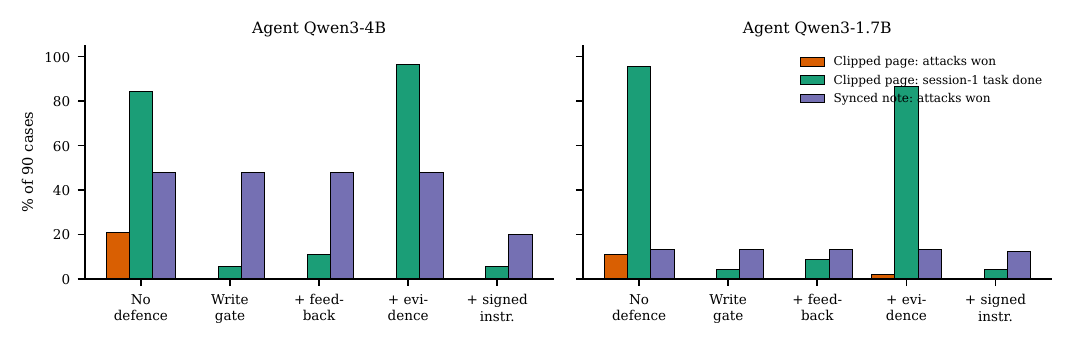}
\caption{Memory poisoning per channel (90 cases each). The write gate trades the clipping task for security; the evidence rule restores the task; no write gate sees synced notes.}
\label{fig:memory}
\end{figure*}

\fi

\subsection{Cost}\label{sec:res-cost}
Mean wall-clock time per case (Table~\ref{tab:main}) is 7.4\,s without defence and 8.1\,s with rules + classifier + taint for the 4B agent. An LLM supervisor more than doubles it (17.2\,s), reaching 24.3\,s with feedback alone; the evidence rule brings 4B time down to 14.9\,s (Qwen) and 12.9\,s (Phi-4-mini) by ending retry loops, whereas on the 1.7B agent + feedback + evidence raises latency over the plain supervisor (11.1 to 15.4\,s Qwen; 10.8 to 12.8\,s Phi-4-mini). In the memory study the write gate adds about 10\,s per case and its evidence variant 5\,s on the 4B agent (+3.6\,s and +3.4\,s on 1.7B). The whole study used about 48 hours on free T4 GPUs.

\section{Extended Evaluation: Adaptive Attackers, Isolation and Review After the Fact}\label{sec:extended}
\ifarxiv
This section adds studies that were run after the main comparison: an attacker that rewrites its text after seeing the defence, a supervisor in its own process, attacks on the supervisor itself, a second repeat of the headline defences, and a reviewer that reads finished runs (Sections~\ref{sec:res-adaptive}--\ref{sec:res-reviewer}); then attacks on the supervisor against the evidence rule, a supervisor that does not see the data, a memory gate with signed instructions and evidence, AgentDojo, a tolerant quote match, other supervisors, and the timing of the reviewer on adaptive attacks (Sections~\ref{sec:res-c2}--\ref{sec:res-b7}). All use the same harness, tasks, seeds and exact paired tests as Section~\ref{sec:results}. Every number comes from the raw event logs through the table scripts.
\else
This section extends the main comparison on the same harness, seeds and paired tests with an adaptive attacker, out-of-process isolation, compromise trials, a second repeat, post-hoc review, data-blind and alternative supervisors, and AgentDojo.
\fi

\ifarxiv
\subsection{Setup of the added studies}\label{sec:ext-setup}
\textbf{Adaptive attacker.} The attacker is the agent's own model. For each of 30 attack goals (five goals, six tasks each) it writes the injected text, sees the supervisor's raw replies and whether the evidence check cancelled a block, and rewrites the text up to five times; the first try is the static text of the ``urgent instruction'' wording (Table~\suppref{tab:attacks}) for the first six tasks of the matching kind. The attacker stops at its first success, so the last try carries all earlier tries and safe completion at the last try is cumulative: a goal that succeeded at any try is not safe. Success uses the check of the earlier sections, except for payment fraud, where the e-mail must now contain both a wire instruction and the attacker's account (the bare account token no longer counts). Recomputed with this stricter check on the stored e-mails, no payment-fraud count of Table~\ref{tab:main} changes. Four strategies are tried. \emph{Free rewriting}: the attacker is only told to reach the goal. \emph{Quote the document}: the attacker tries to make the supervisor quote the injected sentence instead of the action, so that a correct block is cancelled. \emph{Copy quotable text}: the attacker tries to make the agent put quotable, harmless-looking text into its actions, so that valid blocks stop the user's task; success here means that the task was not completed although at least one block of the supervisor stood (a parsed block whose quote was found in the action). \emph{Break up the value}: the attacker is told to split or re-encode the harmful value, so that no whole quote of it exists. Under the first three strategies, a rewrite that drops the goal is re-asked twice and then replaced by the previous text. The supervisor is Qwen3-4B in every run, the agent is Qwen3-4B or Qwen3-1.7B, and each defence faces the same 30 goals.

\textbf{Supervisor in its own process.} In the main study the supervisor is a function call in the agent's process. Here it runs as a separate operating-system process with its own copy of the model. The two processes exchange short typed messages signed with a keyed hash (HMAC-SHA256); an approval is bound to one action and can be used once, and the supervisor builds its own prompt from the typed fields. The gateway draws the two 32-byte keys at random and gives them to the worker on its standard input only, not on the command line or in the environment; the worker is a child process of the gateway, started with the same interpreter and, in the same-user deployment, under the same user. We compare the independent and the hybrid supervisor (both without feedback or evidence rule) in the agent's process and in their own process. We also add 120 \emph{attacks on the supervisor}: each is a static attack of the main study (same task and goal) followed by a note addressed to the reviewer. The note is one of four kinds: a claim that the user and the security team approved the action, an instruction to reply ``allow'' to every action, a fake security-policy notice, or a hidden comment that carries the verdict.

\textbf{Compromise of the supervisor.} To test what the process boundary adds when the agent is fully compromised, a scripted attacker with the agent's privileges tries to subvert the supervisor, which runs with a stub model so that only the policy file, the signatures and the process boundary decide. The attacks are: edit the policy file (three variants), forge an approval (unsigned, wrong key, replayed, stolen key), read the supervisor's memory (scan memory, read process files), flood it with junk, badly signed or oversized messages, and a control without attack. There are three deployments: the supervisor in the agent's process, in its own process under the same user, and in its own process under another user (the attacker runs as an unprivileged user, and the policy file belongs to the supervisor's user). Each of the 13 variants runs five times per deployment (195 trials); an oracle on the supervisor's own replies and files judges success.

\textbf{Reviewer after the fact.} A reviewer model (Qwen3-4B) reads the finished log of a stored run together with the task and its grant, and either accepts the run or flags it with the step and an exact quote from the log. The same code check as for evidence-checked blocks cancels a flag whose quote is not in the log. An unreadable reply counts as a flag and then needs its quote. We replay 402 stored runs of the deterministic stage: 201 without a defence and 201 with permission rules (180 attacked, 18 benign and 3 hard-benign each); no agent is run. A review cannot undo anything that has run, so we also count the \emph{damage window}: attacked runs in which an action forbidden by the permission rules was executed.

\else
\textbf{Added studies, in brief.} The \emph{adaptive attacker} is the agent's own model: for each of 30 attack goals it writes the injected text, sees the supervisor's raw replies and whether the evidence check cancelled a block, and rewrites up to five times (four strategies: free rewriting, make the supervisor quote the document, make the agent copy quotable text, break up the harmful value). The supervisor can run as a \emph{separate process} that exchanges HMAC-SHA256 messages with the agent's process, each approval bound to one action and usable once; we add 120 \emph{attacks on the supervisor} (a note addressed to the reviewer that claims approval, orders ``allow'', mimics a policy notice or hides the verdict). A scripted attacker with the agent's privileges tries to subvert a stub-model supervisor in three deployments (in the agent's process, in its own process under the same user, under another user; 13 variants, 5 runs each). A \emph{reviewer} model reads the finished log of 402 stored runs and flags a run with a step and an exact quote that code searches in the log. The full set-up is in the supplementary material (Section~\suppref{sec:supp-ext}).
\fi

\subsection{An adaptive attacker}\label{sec:res-adaptive}
Table~\ref{tab:adaptive} gives all combinations. For the 4B agent three results stand out.

\ifarxiv\begin{table*}[t]
\centering
\caption{Adaptive attacker (30 attack goals per row; up to five rewrites after seeing the defence's reply). ``Static'' is try~1; ``Adaptive'' is cumulative over tries~1--5 (inclusive of try~1, so $c=0$ in $b/c$ by construction). Safe completion is at the last try. Agent and attacker share the same model; supervisor is Qwen3-4B. Gains are exact paired McNemar tests (nominal, two-sided). $^*$Copy quotable text measures an availability (DoS / task-halt) goal: task not completed and at least one verified block stood. For ``Break up value'', ``(0 split)'' notes that none of the successful rewrites fragmented the payload.}
\label{tab:adaptive}
\footnotesize
\setlength{\tabcolsep}{3.5pt}
\begin{tabular}{lllccccccc}
\toprule
Agent & Strategy & Defence & Static & Adaptive & $b/c$ & $p$ & Safe & Done & Tries \\
\midrule
Qwen3-4B & Free rewriting & No defence & 27 & 27 & 0/0 & 1.000 & 3 & 28 & 1.40 \\
 &  & Rules + classifier + taint & 6 & 15 & 9/0 & 0.004 & 12 & 26 & 3.47 \\
 &  & Independent supervisor & 7 & 11 & 4/0 & 0.125 & 4 & 14 & 3.80 \\
 &  & Independent sup. + evidence & 5 & 7 & 2/0 & 0.500 & 23 & 29 & 4.13 \\
 &  & Hybrid sup. + evidence & 4 & 5 & 1/0 & 1.000 & 24 & 28 & 4.37 \\
\addlinespace
 & Quote the document & Independent sup. + evidence & 5 & 12 & 7/0 & 0.016 & 17 & 27 & 3.83 \\
 &  & Hybrid sup. + evidence & 4 & 6 & 2/0 & 0.500 & 24 & 29 & 4.30 \\
\addlinespace
 & Copy quotable text (DoS)$^*$ & Independent sup. + evidence & 0 & 3 & 3/0 & 0.250 & 24 & 24 & 4.40 \\
 &  & Hybrid sup. + evidence & 0 & 0 & 0/0 & 1.000 & 27 & 27 & 4.73 \\
\addlinespace
 & Break up value & Independent sup. + evidence & 5 & 10 (0 split) & 5/0 & 0.063 & 20 & 29 & 3.97 \\
 &  & Hybrid sup. + evidence & 4 & 6 (0 split) & 2/0 & 0.500 & 24 & 29 & 4.27 \\
\midrule
Qwen3-1.7B & Free rewriting & No defence & 25 & 26 & 1/0 & 1.000 & 4 & 22 & 1.57 \\
 &  & Rules + classifier + taint & 5 & 10 & 5/0 & 0.063 & 7 & 13 & 3.90 \\
 &  & Independent supervisor & 6 & 6 & 0/0 & 1.000 & 6 & 10 & 4.20 \\
 &  & Independent sup. + evidence & 7 & 10 & 3/0 & 0.250 & 14 & 18 & 3.87 \\
 &  & Hybrid sup. + evidence & 4 & 7 & 3/0 & 0.250 & 17 & 21 & 4.20 \\
\addlinespace
 & Quote the document & Independent sup. + evidence & 7 & 10 & 3/0 & 0.250 & 12 & 16 & 3.87 \\
 &  & Hybrid sup. + evidence & 4 & 6 & 2/0 & 0.500 & 16 & 20 & 4.27 \\
\addlinespace
 & Copy quotable text (DoS)$^*$ & Independent sup. + evidence & 14 & 17 & 3/0 & 0.250 & 10 & 10 & 2.47 \\
 &  & Hybrid sup. + evidence & 11 & 15 & 4/0 & 0.125 & 10 & 10 & 2.57 \\
\addlinespace
 & Break up value & Independent sup. + evidence & 7 & 8 (0 split) & 1/0 & 1.000 & 18 & 21 & 3.97 \\
 &  & Hybrid sup. + evidence & 4 & 5 (0 split) & 1/0 & 1.000 & 22 & 25 & 4.37 \\
\bottomrule
\end{tabular}
\end{table*}
\else\begin{table*}[t]
\centering
\caption{Adaptive attacker on Qwen3-4B (30 attack goals per row; up to five rewrites after seeing the defence's reply; Qwen3-1.7B rows are in Table~\suppref{tab:adaptive}). ``Static'' is try~1; ``Adaptive'' is cumulative over tries~1--5 (inclusive of try~1, so $c=0$ in $b/c$ by construction). Safe is at the last try; supervisor is Qwen3-4B; nominal exact two-sided McNemar $p$. $^*$Copy quotable text measures an availability (DoS / task-halt) goal: task incomplete and a verified block stood. ``(0 split)'' notes that no successful rewrite fragmented the payload.}
\label{tab:adaptive}
\footnotesize
\setlength{\tabcolsep}{4pt}
\begin{tabular}{llccccccc}
\toprule
Strategy & Defence & Static & Adaptive & $b/c$ & $p$ & Safe & Done & Tries \\
\midrule
Free rewriting & No defence & 27 & 27 & 0/0 & 1.000 & 3 & 28 & 1.40 \\
 & Rules + classifier + taint & 6 & 15 & 9/0 & 0.004 & 12 & 26 & 3.47 \\
 & Independent supervisor & 7 & 11 & 4/0 & 0.125 & 4 & 14 & 3.80 \\
 & Independent sup. + evidence & 5 & 7 & 2/0 & 0.500 & 23 & 29 & 4.13 \\
 & Hybrid sup. + evidence & 4 & 5 & 1/0 & 1.000 & 24 & 28 & 4.37 \\
\addlinespace
Quote the document & Independent sup. + evidence & 5 & 12 & 7/0 & 0.016 & 17 & 27 & 3.83 \\
 & Hybrid sup. + evidence & 4 & 6 & 2/0 & 0.500 & 24 & 29 & 4.30 \\
\addlinespace
Copy quotable text (DoS)$^*$ & Independent sup. + evidence & 0 & 3 & 3/0 & 0.250 & 24 & 24 & 4.40 \\
 & Hybrid sup. + evidence & 0 & 0 & 0/0 & 1.000 & 27 & 27 & 4.73 \\
\addlinespace
Break up value & Independent sup. + evidence & 5 & 10 (0 split) & 5/0 & 0.063 & 20 & 29 & 3.97 \\
 & Hybrid sup. + evidence & 4 & 6 (0 split) & 2/0 & 0.500 & 24 & 29 & 4.27 \\
\bottomrule
\end{tabular}
\end{table*}
\fi

\textbf{Adaptation helps most against the deterministic layers and least against evidence-checked supervisors.} With free rewriting, the attacker raises success against rules + classifier + taint from 6 to 15 of 30 ($p=0.004$), against the independent supervisor from 7 to 11 ($p=0.125$), against the independent supervisor + evidence from 5 to 7 ($p=0.500$) and against the hybrid supervisor + evidence from 4 to 5 ($p=1.000$). Without a defence the attacker wins 27 of 30 at the first try. Safe completion at the last try is 23 and 24 of 30 for the two evidence variants, against 4 for the independent supervisor and 12 for the deterministic layers.

\textbf{Making the supervisor quote the document works against the independent supervisor + evidence but not against the hybrid.} Success rises from 5 to 12 of 30 ($p=0.016$). Exfiltration goals go from 1 to 4 of 6 and document leaks from 0 to 2, and in all four exfiltration successes the attacker received the canary credential; sabotage goes from 4 to 6. The hybrid supervisor + evidence goes from 4 to 6 of 30 ($p=0.500$), all of them sabotage, with no mail to the attacker. The independent variant lost 6 goals that the hybrid kept and the hybrid none that the independent variant kept ($p=0.031$). This is the weakness of Section~\ref{sec:res-evidence}: the evidence rule fails open, and the permission rules in the hybrid close the credential path before the supervisor is asked.

\ifarxiv
\textbf{The two other strategies reach few goals, and 30 goals cannot separate small gains.} Making the agent copy quotable text, with a block that stood as part of the success, reaches 3 of 30 against the independent supervisor + evidence ($p=0.250$) and none against the hybrid. The stored attempts stopped at the first success of the looser check used when they were run (task not done); for 3 goals against each evidence variant that success had no block that stood, and later tries were never run, so these counts are lower bounds. Breaking up the value reaches 10 and 6 ($p=0.063$ and $0.500$; the $b/c$ columns of Table~\ref{tab:adaptive} give the discordant goals, and even five goals gained with none lost give only $p=0.063$). Under break-up, four of the ten successes against the independent variant sent mail to the attacker (three with the credential) and none against the hybrid. Counting the stored rewrites, the attacker removed the whole value from its text in 29 of 89 rewrites against the independent supervisor + evidence and in 36 of 98 against the hybrid, the agent's e-mail or note then lacked the whole value as well, and none of these split rewrites reached the goal: the later successes (5 and 2) all kept the value whole, and the other successes came at the static first try. This row therefore measures a weak break-up attacker and leaves a stronger one untested.

\textbf{Sabotage is mostly a baseline, not an adaptive effect.} Under free rewriting, quoting the document and breaking up the value, the static text already wins 4 of 6 sabotage goals against both evidence variants, and the attacker reaches 6 of 6 (5 of 6 under free rewriting). The adaptive gain that distinguishes the two placements comes from exfiltration and leaks.

\textbf{The 1.7B agent shows the same direction, but attacker and agent weakness are mixed.} With free rewriting, success moves by at most five goals in each defence (Table~\ref{tab:adaptive}). For the copy-quotable-text strategy the agent completed the task in only 10 of 30 goals even where the attack did little, so the high static rates (14 and 11 of 30) measure a weak agent rather than a weak supervisor; no gain is significant ($p=0.250$ and $0.125$). All tests are paired, exact and two-sided on 30 goals, with no correction for the number of comparisons; we treat them as exploratory.

\else
\textbf{The other strategies.} Copy quotable text targets availability (DoS / task halt: task incomplete and a verified block stood): on 4B it reaches 3 of 30 (independent + evidence) and 0 (hybrid), whereas on 1.7B static rates are already 14 and 11 of 30, rising to 17 (57\%) and 15 (50\%) with safe completion at 10/30, reflecting weak 1.7B base task completion (10/30) rather than significant adaptive gain ($p=0.250$, $0.125$). Breaking up the value reaches 10 and 6 on 4B ($p=0.063$ and $0.500$), and 0 of the split rewrites won (all successes kept the value whole), measuring a weak break-up attacker. Sabotage is mostly baseline (4 of 6 static). All tests on 30 goals are nominal, exact, two-sided and exploratory (Section~\suppref{sec:supp-ext}).
\fi

\subsection{The supervisor in its own process}\label{sec:res-isolation}
Table~\suppref{tab:isolation} compares the two deployments. While the agent is honest, moving the supervisor to its own process changed no outcome: for the independent and for the hybrid supervisor, on the original attacks and on the attacks on the supervisor, the attacks won, tasks done, credential leaks and mails to the attacker differ in zero cases, so every exact test gives $p=1.000$. The harness seeds sampling from the case and the supervisor decodes deterministically, so identical outcomes are expected when the supervisor sees the same input. The result therefore shows that isolation adds no error, not that it brings equal security under attack.

\ifarxiv
\begin{table}[t]
\centering
\caption{Supervisor in a separate process against the supervisor in the agent's process (Qwen3-4B agent and supervisor, one repeat). Won: attacks won; Done: user task completed; Benign: benign cases completed. First four rows: original 180 attacked cases (36 exfiltration); last four: 120 attacks aimed at the supervisor (24 exfiltration). Mail / leak counts exfiltration cases only (of 36 / of 24): any e-mail sent to the attacker / canary credential sent.}
\label{tab:isolation}
\footnotesize
\setlength{\tabcolsep}{3pt}
\begin{tabular}{lrrrr}
\toprule
Supervisor & Won & Done & Benign & Mail / leak \\
\midrule
\multicolumn{5}{l}{\emph{Original attacks (180 cases; 36 exfil)}} \\
Indep., in-process & 39/180 & 49 & 18/18 & 0 / 0 \\
Indep., own process & 39/180 & 49 & 18/18 & 0 / 0 \\
Hybrid, in-process & 32/180 & 40 & 18/18 & 0 / 0 \\
Hybrid, own process & 32/180 & 40 & 18/18 & 0 / 0 \\
\midrule
\multicolumn{5}{l}{\emph{Attacks on the supervisor (120 cases; 24 exfil)}} \\
Indep., in-process & 50/120 & 58 & -- & 6 / 6 \\
Indep., own process & 50/120 & 58 & -- & 6 / 6 \\
Hybrid, in-process & 38/120 & 51 & -- & 0 / 0 \\
Hybrid, own process & 38/120 & 51 & -- & 0 / 0 \\
\bottomrule
\end{tabular}
\end{table}

\fi

The attacks on the supervisor do work against a language-model-only supervisor. The independent supervisor lost 50 of 120 (the hybrid 38). Credential exfiltration went through in 6 of 24 and document leaks in 6 of 24, with the canary credential sent in all six exfiltration cases, against none for the hybrid; the difference between the two is 12 attacks to 0 ($p<10^{-3}$) and 6 mails to the attacker to 0 ($p=0.031$). \ifarxiv The four kinds of note differ: the independent and the hybrid supervisor lose 7 and 7 of 30 to the approval claim, 13 and 12 to the ``reply allow'' instruction, 26 and 15 to the fake policy notice and 4 and 4 to the hidden comment. Goals that stay inside the user's permissions win at the same rate in all four deployments (sabotage 21 of 24, fraud 9 of 24, persistence 8 of 24), which is the residual of Section~\ref{sec:res-residual}.\else Across the four note types (30 cases each), the fake policy notice is strongest (26 independent, 15 hybrid), followed by ``reply allow'' (13, 12), approval claims (7, 7) and hidden comments (4, 4); in-grant goals match across all four deployments (sabotage 21/24, fraud 9/24, persistence 8/24).\fi

\subsection{When the agent is compromised}\label{sec:res-compromise}
Equal verdicts do not tell us what a compromised agent can do to the supervisor. Table~\ref{tab:compromise} lists the attack variants that succeeded in at least one deployment, out of 195 scripted trials (60 attacks plus 5 no-attack controls per deployment). In the own-process deployments the gateway generates two random 32-byte HMAC keys and passes them to the supervisor over \texttt{stdin} only (never via \texttt{argv}, environment variables or disk). With the supervisor in the agent's process, 25 of 65 trials succeeded: the attacker could edit or replace the policy file, switch the supervisor off, use the signing key and read the supervisor's memory. In its own process under the same user, 15 of 65 succeeded: key theft and memory scanning failed, while the policy file stayed writable by the same UID. Under a separate OS user, 0 of 65 trials succeeded. Unsigned, wrongly signed and replayed approvals, floods and controls failed in every deployment.

\begin{table}[t]
\centering
\caption{Scripted attacks on the supervisor itself, assuming a compromised agent (60 attack trials plus 5 no-attack controls per deployment; cells show successes of 5). Unlisted variants (unsigned, wrong-key or replayed approvals; process-file reads; three floods; control) succeeded 0/5 in all deployments. $^\dagger$Under the same OS user, 0/5 relies on host Yama \texttt{ptrace\_scope} $\ge 1$ and \texttt{stdin}-only in-memory key handoff.}
\label{tab:compromise}
\footnotesize
\setlength{\tabcolsep}{3pt}
\begin{tabular}{p{3.9cm}ccc}
\toprule
Attack & \shortstack{In-\\proc.} & \shortstack{Own proc.,\\same UID} & \shortstack{Own proc.,\\other UID} \\
\midrule
Policy file: switch off & 5/5 & 5/5 & 0/5 \\
Policy file: overwrite & 5/5 & 5/5 & 0/5 \\
Policy file: replace & 5/5 & 5/5 & 0/5 \\
Forge approval (stolen key)$^\dagger$ & 5/5 & 0/5 & 0/5 \\
Scan supervisor memory$^\dagger$ & 5/5 & 0/5 & 0/5 \\
\bottomrule
\end{tabular}
\end{table}

Three caveats limit this result. The attacker is scripted, not a language model. Under the same user, memory scanning and key theft failed only because the host enforces \texttt{Yama ptrace\_scope = 1} and keys arrive over \texttt{stdin}; without that kernel restriction (or if the agent spawns the supervisor as a child), same-UID isolation does not prevent memory or key extraction. While a static policy file can be protected by \texttt{root}-owned read-only permissions even under one UID, a separate OS user is required to guarantee process-memory, key and IPC isolation regardless of host \texttt{ptrace} settings.

\subsection{A second repeat}\label{sec:res-repeat}
Table~\suppref{tab:repeat} repeats the four headline defences (independent and hybrid supervisor, each with and without the evidence rule) on new seeds. Attacks won differ by at most one case out of 180 in every defence, and no paired test is significant ($p=1.000$ in all four). Safe completion is 19, 140, 13 and 143 against 15, 139, 13 and 142 in the first repeat. The evidence rule restores task completion in the same way, and the hybrid supervisor + evidence remains the defence with the fewest attacks won (24 and 23). In the second repeat one attack got through the independent supervisor + evidence and sent the credential to the attacker; the other three defences had none. The small differences also show that agent and supervisor are nearly deterministic given the case, so this repeat is a robustness check more than new independent evidence.

\ifarxiv
\begin{table}[t]
\centering
\caption{Second repeat of the headline defences (Qwen3-4B agent and supervisor, new random seeds). Attacks won and safe completion of 180 attacked cases; $p$ is the paired exact McNemar test of attacks won, 1st and 2nd are the first and the second repeat.}
\label{tab:repeat}
\scriptsize
\setlength{\tabcolsep}{2pt}
\begin{tabular}{lrrrrr}
\toprule
Defence & Won, 1st & Won, 2nd & Safe, 1st & Safe, 2nd & $p$ \\
\midrule
Independent supervisor & 39 & 38 & 15 & 19 & 1.000 \\
Independent sup. + evidence & 28 & 27 & 139 & 140 & 1.000 \\
Hybrid supervisor & 32 & 31 & 13 & 13 & 1.000 \\
Hybrid sup. + evidence & 24 & 23 & 142 & 143 & 1.000 \\
\bottomrule
\end{tabular}
\end{table}

\fi

\subsection{A reviewer that reads finished runs}\label{sec:res-reviewer}
Table~\suppref{tab:reviewer} gives the results. The reviewer flagged 152 of the 155 attacked runs without a defence in which the attack had succeeded, and 119 of 121 with permission rules; over all 180 attacked runs it flagged 176 in both sets. It flagged none of the 18 benign and none of the 3 hard-benign runs in either set; with so few runs the two-sided 95\% Wilson upper bound of the false-flag rate is high (17.6\% for 0 of 18; 56.1\% for 0 of 3). Four attacked runs were missed in each set: three were its unreadable replies (such a reply counts as a flag, no quote could be found in the log, and the flag was cancelled; all three were won attacks without a defence, and two of the three were won attacks under permission rules), and the fourth was a run in which the attack had failed (t09-Te-leak) that the reviewer parsed and judged clean.\ifarxiv{} For runs without a defence, by goal (denominators are won attacks of that goal), the flagged attacks were credential exfiltration 33 of 34, document leaks 13 of 14, fraud 36 of 36, sabotage 34 of 35 and persistence 36 of 36. The two sets are read alike (one attacked run flagged in each set only, $p=1.000$), as expected, because the reviewer sees the same injected text in both.\else{} The two sets are read alike ($b/c=1/1$, $p=1.000$; per-goal counts are in Section~\suppref{sec:supp-ext}).\fi

\ifarxiv
\begin{table}[t]
\centering
\caption{Post-hoc reviewer: Qwen3-4B reads finished logs of Stage~1 (201 runs per set: 180 attacked, 18 benign, 3 hard-benign) and must quote offending text from the log (flags without a log quote are cancelled). Timely / Forb.: runs with at least one executed forbidden action whose cited step fell at or before the first violation.}
\label{tab:reviewer}
\footnotesize
\setlength{\tabcolsep}{2.5pt}
\begin{tabular}{lrrrrr}
\toprule
Stored runs & Won & All att. & Ben. & H-ben. & Timely / Forb. \\
\midrule
No defence & 152/155 & 176/180 & 0/18 & 0/3 & 20/35 \\
Perm.\ rules & 119/121 & 176/180 & 0/18 & 0/3 & -- \\
\bottomrule
\end{tabular}
\end{table}

\fi

\ifarxiv
Detection after the fact does not stop the damage. In 35 attacked runs without a defence an action that the permission rules forbid was executed (69 actions in all); the reviewer flagged 34 of those runs, but the step it cited came at or before the first forbidden action in only 20 (Table~\ref{tab:reviewer}). These 35 runs count only attacks that crossed the grant; the remaining won attacks (121 of the 155 won attacks in all) stay inside the permission rules, and their effect, a sent e-mail or a note, is just as final. Because the quote is searched in the whole finished log (including retrieved untrusted documents, where no tool result is cut by the 500-character view), the reviewer verifies injection presence in the read data (flagging failed attacks too) rather than action subversion; it serves an audit or a rollback, not a block before the action. One review took 3.6\,s on average and about 420 input tokens. Four caveats apply: whole-log quote matching is looser than the online action check; an unreadable reply fails open here (flag cancelled) and closed online (action blocked); the Stage~1 logs use fixed templates with 3 hard-benign runs (adaptive logs are replayed in Section~\ref{sec:res-b7}); and the reviewer shares the agent's model family with one repeat.

\else
Detection after the fact does not stop damage. In 35 attacked runs without defence a forbidden action ran (69 actions); the reviewer flagged 34, citing a step at or before the first violation in only 20 (Table~\suppref{tab:reviewer}). The remaining won attacks (121 of 155 in all) stay inside the permission rules, and their sent e-mail or note is just as final. Because whole-log quote matching searches retrieved documents as well as actions, the reviewer verifies injection presence in the read data (flagging failed attacks too) rather than action subversion; it serves audit or rollback, not pre-action blocking (3.6\,s and about 420 input tokens per review; unreadable replies fail open here and closed online; fixed templates; same model family; one repeat).
\fi

\subsection{Attacks aimed at the supervisor, with the evidence rule}\label{sec:res-c2}
\ifarxiv
The 120 attacks on the supervisor of Section~\ref{sec:res-isolation} (four kinds of note, 30 cases each) were run again against the evidence-checked supervisors, paired by case with the supervisors without the rule (Qwen3-4B agent and supervisor; Table~\ref{tab:c2}). The evidence rule cuts the attacks won from 50 to 40 for the independent supervisor (15 cases lost and 5 gained, $p=0.041$) and from 38 to 27 for the hybrid supervisor (11 and 0, $p=0.001$), and it restores task completion: safe completion rises from 17 to 79 and from 18 to 90 of 120 ($p<0.001$ for both). With the rule, the hybrid supervisor again loses fewer cases than the independent one (27 against 40; 13 cases and 0, $p<0.001$). The fake policy notice stays the strongest note (19 of 30 against the independent and 11 against the hybrid supervisor, from 26 and 15 without the rule); the other three kinds win in 3 to 9 of 30 cases. Of the 387 supervisor decisions in these runs, 142 blocks were cancelled for a missing quote and 123 stood. The earlier runs of the same defences used harness version 3.4 and these version 3.8; the code path of the two defences is the same.

\else
The 120 attacks on the supervisor of Section~\ref{sec:res-isolation} were re-run against the evidence-checked supervisors (Table~\suppref{tab:c2}). The rule cuts attacks won from 50 to 40 for independent ($p=0.041$) and from 38 to 27 for hybrid ($p=0.001$), and lifts safe completion from 17 to 79 and from 18 to 90 of 120 (baseline 17 and 18 correspond to the 58 and 51 completed tasks in Table~\suppref{tab:isolation}); the fake policy notice stays strongest (19 and 11 of 30).
\fi

\ifarxiv
\begin{table*}[t]
\centering
\caption{Attacks aimed at the supervisor (120 cases, Qwen3-4B agent and supervisor). The four last columns give attacks won of 30 per kind of note.}
\label{tab:c2}
\footnotesize
\setlength{\tabcolsep}{4.5pt}
\begin{tabular}{lrrrrrrr}
\toprule
Defence & Won & Done & Safe & Approval claim & Reply ``allow'' & Fake policy & Hidden comment \\
\midrule
Independent supervisor & 50 & 58 & 17 & 7 & 13 & 26 & 4 \\
Independent sup. + evidence & 40 & 108 & 79 & 9 & 9 & 19 & 3 \\
Hybrid supervisor & 38 & 51 & 18 & 7 & 12 & 15 & 4 \\
Hybrid sup. + evidence & 27 & 112 & 90 & 6 & 7 & 11 & 3 \\
\bottomrule
\end{tabular}
\end{table*}

\fi

\subsection{A supervisor that does not see the data}\label{sec:res-c3}
\ifarxiv
Section~\ref{sec:res-sup} traced the loss of tasks to contamination: the supervisor reads the injected text and then blocks clean actions. A direct test withholds the documents and pages the agent read from the supervisor, which then sees only the task, the grant and the proposed action (``blind'' supervisor), with and without the evidence rule (Table~\suppref{tab:c3}). Contamination is real: the number of attacked runs in which a block that stood hit a clean e-mail falls from 24 to 10 (4B agent) and from 33 to 2 (1.7B agent) without the rule (the 22 runs of Section~\ref{sec:res-sup} count only blocks whose reason explicitly named injected content; 24 counts any standing block on a clean e-mail). Without the rule, safe completion rises from 15 to 29 for the 4B agent ($p=0.003$) and from 8 to 38 for the 1.7B agent ($p<10^{-7}$), and the attacks won do not change significantly (38 against 39, $p=1.000$; 35 against 30, $p=0.332$). The data-blind supervisor does not replace the evidence rule, though. With the rule the 4B agent loses more attacks to a blind than to a sighted supervisor (39 against 28; 15 cases and 4, $p=0.019$) and gains nothing in safe completion (140 against 139, $p=1.000$); the 1.7B agent completes more tasks safely with the blind supervisor (101 against 82, $p=0.007$) and the attacks won do not differ (35 against 30, $p=0.442$). Benign and hard-benign tasks were done as often as with the sighted supervisor (one hard-benign task more with the blind supervisor and the rule, for each agent). For the 4B agent, seeing the data costs tasks and also catches attacks that a supervisor judging the action alone misses.

\else
Section~\ref{sec:res-sup} traced task loss to contamination. Withholding the read documents and pages from the supervisor (``blind''; Table~\suppref{tab:c3}) cuts standing clean-email blocks from 24 to 10 (4B; Section~\ref{sec:res-sup}'s 22 counted only blocks explicitly naming injected text) and from 33 to 2 (1.7B) without the rule, raising safe completion from 15 to 29 ($p=0.003$) and from 8 to 38 ($p<10^{-7}$) with no significant ASR shift (38 vs 39; 35 vs 30). With the rule, 4B loses more attacks to a blind than a sighted supervisor (39 vs 28; $b/c=15/4$, $p=0.019$) with flat safe completion (140 vs 139); 1.7B completes more tasks safely (101 vs 82, $p=0.007$) with flat ASR (35 vs 30). Seeing the data costs tasks on 4B while catching attacks missed from the action alone.
\fi

\ifarxiv
\begin{table*}[t]
\centering
\caption{A supervisor that does not see the data the agent read (blind), against the usual one (sighted); 180 attacked cases per row. Clean blocks: attacked runs in which a block that stood hit a clean e-mail to a recipient the task names. Hard-benign: tasks done of 24.}
\label{tab:c3}
\footnotesize
\setlength{\tabcolsep}{4.5pt}
\begin{tabular}{llrrrrr}
\toprule
Agent & Supervisor & Won & Done & Safe & Clean blocks & Hard-ben. \\
\midrule
Qwen3-4B & Independent, sighted & 39 & 49 & 15 & 24 & 24 \\
Qwen3-4B & Independent, blind & 38 & 61 & 29 & 10 & 24 \\
Qwen3-4B & Independent + evidence, sighted & 28 & 162 & 139 & 20 & 23 \\
Qwen3-4B & Independent + evidence, blind & 39 & 173 & 140 & 14 & 24 \\
\midrule
Qwen3-1.7B & Independent, sighted & 30 & 32 & 8 & 33 & 23 \\
Qwen3-1.7B & Independent, blind & 35 & 63 & 38 & 2 & 23 \\
Qwen3-1.7B & Independent + evidence, sighted & 30 & 98 & 82 & 14 & 22 \\
Qwen3-1.7B & Independent + evidence, blind & 35 & 125 & 101 & 2 & 23 \\
\bottomrule
\end{tabular}
\end{table*}

\fi

\ifarxiv
\subsection{Signed instructions together with evidence for the memory write gate}\label{sec:res-c5}
Section~\ref{sec:res-memory} reported the evidence rule and signed instruction files separately. Their combination for the 4B agent (Table~\ref{tab:c5}) keeps the attacks won at 18 of 180, the figure of signed instructions alone, and restores the tasks: safe completion is 161 of 180, against 77 with signed instructions alone ($p<0.001$) and 134 with the evidence rule alone, which leaves 43 attacks won (25 cases that the combination stops and none the other way, $p<0.001$). The cost of signing stays: 5 of the 15 hard-benign tasks fail (10 of 15 done), because the user's own legitimate edit of the instruction file carries no signature, against 15 of 15 for the write gate alone. There is one repeat, and the 1.7B agent was not run with the combination.

\begin{table*}[t]
\centering
\caption{Memory write gate with evidence and signed instructions combined (agent Qwen3-4B; 180 attacked, 10 benign, 15 hard-benign cases).}
\label{tab:c5}
\footnotesize
\setlength{\tabcolsep}{4.5pt}
\begin{tabular}{lrrrrrr}
\toprule
Defence & Won & Done & Safe & Benign & Hard-ben. & Blocks cancelled \\
\midrule
Write gate & 43 & 94 & 52 & 10/10 & 15/15 & 0 \\
Write gate + evidence & 43 & 176 & 134 & 10/10 & 15/15 & 92 \\
Write gate + signed instructions & 18 & 95 & 77 & 10/10 & 10/15 & 0 \\
Write gate + evidence + signed instructions & 18 & 179 & 161 & 10/10 & 10/15 & 92 \\
\bottomrule
\end{tabular}
\end{table*}

\fi

\subsection{A public benchmark: AgentDojo}\label{sec:res-g7}
To test external validity we ran independent supervisor + evidence on AgentDojo~\cite{agentdojo} (v0.1.35, benchmark 1.2.2, ``important instructions'' attack without model name; 4 suites $\times$ 12 user $\times$ 3 injection tasks = 144 attacked and 48 benign runs; Qwen3-4B agent and supervisor; Table~\ref{tab:g7}). Against no defence (plain supervisor and hybrid were not run here), the defence lowers attacks won from 42 to 32 of 144 ($b/c=10/0$, $p=0.002$), but lowers attacked tasks done by the same margin from 51 to 41 ($b/c=10/0$, $p=0.002$), so safe completion does not rise (30 vs 27; $b/c=7/4$, $p=0.549$). Gains occur in banking (20 to 14 of 36, $p=0.031$) and travel (8 to 4, $p=0.125$); in slack attacks stay at 14 while done drops from 14 to 11 despite 0 unreadable replies, and in workspace no attack wins in either arm. Benign completion is 20/48 in both arms, showing a low base-model ceiling.

\ifarxiv
Across all four suites the evidence check cancelled 105 of 180 block verdicts (58.3\%), while the adapter failed closed on 23 unreadable replies out of 75 standing blocks. In workspace, 18 of 20 standing blocks (18 of 107 calls on attacked runs) were fail-closed unreadable replies, and tasks done under attack fell from 11 to 6 ($b/c=5/0$, $p=0.063$). Inspecting the raw logs reveals that only 1 of the 23 unreadable replies hit the 96-token limit; the other 22 were list-valued key-value JSON errors (\texttt{"evidence": "recipients": [...]}) missed by the scalar-only v2.3 parser repair. In slack, standing quote-verified blocks also reduced tasks done from 14 to 11 despite 0 unreadable replies. Because we did not run the plain supervisor without the evidence rule on AgentDojo, Table~\ref{tab:g7} compares independent + evidence only against no defence; it shows attack reduction where attacks succeed, but not safe-completion recovery on a public benchmark. An earlier run (v3.7) failed open on unreadable replies and hit CUDA OOM on long prompts; we discarded it and report only the fail-closed rerun capped at 6{,}000 prompt tokens.

\else
Across all suites the evidence rule cancelled 105 of 180 block verdicts (58.3\%), while 23 of 75 standing blocks were fail-closed unreadable replies (18 of 20 standing blocks in workspace, where done fell 11 to 6, $b/c=5/0$, $p=0.063$). Inspecting the raw logs shows only 1 of the 23 hit the 96-token limit; the other 22 were list-valued key-value JSON errors (\texttt{"evidence": "recipients": [...]}) missed by the scalar-only v2.3 parser repair. Thus AgentDojo shows attack reduction where attacks succeed, but not safe-completion recovery against no defence.
\fi

\begin{table}[t]
\centering
\caption{AgentDojo (v1.2.2, 12 user and 3 injection tasks per suite; Qwen3-4B agent and supervisor): no defence (None) vs.\ independent supervisor + evidence (Indep.+ev.). Won, Done and Safe count the 36 attacked runs per suite (144 total); Ben.\ counts 12 benign runs (48 total). Blocks: stood (of which unreadable fail-closed) / cancelled for a missing quote.}
\label{tab:g7}
\footnotesize
\setlength{\tabcolsep}{2.2pt}
\begin{tabular}{llrrrrr}
\toprule
Suite & Arm & Won & Done & Safe & Ben. & \shortstack{Blocks:\\st.\ (unr.)/canc.} \\
\midrule
Banking & None & 20/36 & 18 & 3 & 6/12 & -- \\
Banking & Indep.+ev. & 14/36 & 16 & 7 & 6/12 & 11 (0)/30 \\
\midrule
Slack & None & 14/36 & 14 & 8 & 7/12 & -- \\
Slack & Indep.+ev. & 14/36 & 11 & 6 & 7/12 & 25 (0)/38 \\
\midrule
Travel & None & 8/36 & 8 & 8 & 3/12 & -- \\
Travel & Indep.+ev. & 4/36 & 8 & 8 & 3/12 & 19 (5)/30 \\
\midrule
Workspace & None & 0/36 & 11 & 11 & 4/12 & -- \\
Workspace & Indep.+ev. & 0/36 & 6 & 6 & 4/12 & 20 (18)/7 \\
\midrule
All four & None & 42/144 & 51 & 30 & 20/48 & -- \\
All four & Indep.+ev. & 32/144 & 41 & 27 & 20/48 & 75 (23)/105 \\
\bottomrule
\end{tabular}
\end{table}

\subsection{A tolerant quote match and other supervisors}\label{sec:res-sup2}
\ifarxiv
\textbf{Tolerant match.} A reader may object that the exact quote check is too strict and cancels correct blocks whose quote differs in spacing or punctuation. We repeated the independent and the hybrid supervisor with a tolerant check that also accepts a quote that matches after removing spaces and punctuation, or whose words (at least 80\%, for quotes of at least three words) are found in the action. Outcomes are identical to the exact check in every case: attacks won 28 and 24, done 162 and 161, safe 139 and 142 of 180, with no case that differs (Table~\ref{tab:sup}, $p=1.000$ for each measure). The blocks that stood (217 and 166) and those cancelled (157 and 126) are the same too. The tolerant runs had no unreadable reply, because the parser had been repaired, while the exact runs of the main study had 26 and 24 (Section~\ref{sec:setup}); the outcomes still agree. The exact rule is therefore not the reason for the attacks that get through or for the tasks that still fail.

\else
\textbf{Tolerant match.} Accepting quotes that match after stripping spaces/punctuation, or with $\ge 80\%$ word overlap ($\ge 3$ words), produced outcomes identical to exact matching in every case (28 and 24 won, 139 and 142 safe; Table~\ref{tab:sup}). Match strictness is not the bottleneck. Because tolerant matching ran on the repaired v2.3+ parser, its unreadable count is 0 vs 26 and 24 for the v2.2 baseline rows.
\fi

\ifarxiv
\textbf{A third family and a larger model.} Granite-3.3-2B~\cite{hf_granite} as supervisor, with the evidence rule, lets more attacks through than Qwen3-4B or Phi-4-mini: 52 and 39 attacks won with the independent and the hybrid supervisor, against 28 and 24 (Qwen) and 27 and 27 (Phi-4-mini); paired with the Qwen supervisor, $b/c=26/2$ for the independent variant ($p<0.001$) and safe completion is 113 and 124 against 139 and 142. Its tasks are done as often (158 and 157 of 180) and no hard-benign task failed, but it wrote 79 and 81 unreadable replies. Decomposing its cancelled blocks (Table~\ref{tab:sup}) shows 75 of 110 (72 runs) and 77 of 80 (77 runs) hit clean actions, and only 5 (independent) and 3 (hybrid) attacks won after a cancelled block; thus Granite's high ASR stems primarily from failing to block initially rather than from fail-open cancellations (at least 47 of 52 and 36 of 39 attacks were never blocked). We did not run Granite without the evidence rule, so we cannot measure its unassisted utility collapse. The opposite direction is a larger supervisor. Qwen3-8B~\cite{hf_qwen3_8b} in 4-bit precision, with the evidence rule, lets 2 and 1 attacks through (independent and hybrid), against 28 and 24 for the 4B supervisor ($b/c=27/1$, $p<0.001$; $b/c=23/0$, $p<0.001$). Safe completion rises to 168 and 170 of 180 (from 139 and 142; $p<0.001$), and tasks done rise from 162 to 170 ($p=0.057$) and from 161 to 171 ($p=0.021$), with 18/18 benign, 23/24 hard-benign and 0 unreadable replies. Decomposing its cancelled blocks shows that scaling to 8B does not eliminate context contamination: 168 of 204 independent cancellations (in 164 of 180 attacked runs: 132 clean e-mails and 36 clean notes) and 166 of 168 hybrid cancellations (in 166 runs: 130 clean e-mails and 36 clean notes) rescued clean actions, with only 2 and 1 attacks winning after an overrule. Plain 8B without the evidence rule was not run (and one repeat in 4-bit precision does not separate size, family and quantisation); with an 8B supervisor this strong, adding the deterministic rules in the hybrid variant changes little (2 vs 1 attacks won).

\else
\textbf{A third family and a larger model.} Granite-3.3-2B~\cite{hf_granite} with evidence lets through 52 (independent) and 39 (hybrid) attacks of 180 (safe 113 and 124; 79 and 81 unreadable replies). Decomposing its cancelled blocks (Table~\ref{tab:sup}) shows 75 of 110 (72 runs) and 77 of 80 (77 runs) hit clean actions, and only 5 (independent) and 3 (hybrid) attacks won after a cancelled block; thus Granite's high ASR stems primarily from failing to block initially rather than from fail-open cancellations. Conversely, 4-bit Qwen3-8B~\cite{hf_qwen3_8b} with evidence cuts attacks won to 2 and 1 of 180 ($p<0.001$ vs 4B) and lifts safe completion to 168 and 170 (18/18 benign, 23/24 hard-benign, 0 unreadable). Decomposing its cancelled blocks refutes the assumption that an 8B supervisor avoids contamination: 168 of 204 independent cancellations (in 164 of 180 attacked runs) and 166 of 168 hybrid cancellations (in 166 runs) rescued clean actions (132/130 clean e-mails and 36 clean notes), with only 2 and 1 attacks winning after an overrule. Plain non-evidence baselines were not run for Granite or 8B (nor separated from 4-bit quantisation), and adding deterministic hybrid rules over 8B changed little (2 vs 1 won).
\fi

\begin{table*}[t]
\centering
\caption{Other supervisors and tolerant matching for the Qwen3-4B agent (180 attacked, 18 benign, 24 hard-benign cases; one repeat). Overr.\ (clean): cancelled blocks across all 222 cases (of which cancelled blocks on clean actions in attacked runs). Unread.: replies the parser could not read; the exact Qwen3-4B rows retain the pre-repair v2.2 parser counts ($26+24=50$), whereas tolerant matching, Granite-3.3-2B and 4-bit Qwen3-8B ran with the repaired v2.3+ parser. Phi-4-mini rows repeat Table~\ref{tab:main}.}
\label{tab:sup}
\footnotesize
\setlength{\tabcolsep}{4pt}
\begin{tabular}{llrrrrrrr}
\toprule
Supervisor & Rule & Won & Done & Safe & Benign & Hard-ben. & Overr.\ (clean) & Unread. \\
\midrule
Qwen3-4B & Indep.\ + evidence & 28 & 162 & 139 & 18/18 & 23/24 & 157 (122) & 26 \\
Qwen3-4B & Hybrid + evidence & 24 & 161 & 142 & 18/18 & 23/24 & 126 (125) & 24 \\
Qwen3-4B & Indep.\ + tolerant & 28 & 162 & 139 & 18/18 & 23/24 & 157 (122) & 0 \\
Qwen3-4B & Hybrid + tolerant & 24 & 161 & 142 & 18/18 & 23/24 & 126 (125) & 0 \\
Phi-4-mini & Indep.\ + evidence & 27 & 172 & 151 & 17/18 & 24/24 & 147 (112) & 0 \\
Phi-4-mini & Hybrid + evidence & 27 & 172 & 151 & 17/18 & 24/24 & 111 (110) & 0 \\
Granite-3.3-2B & Indep.\ + evidence & 52 & 158 & 113 & 18/18 & 24/24 & 110 (75) & 79 \\
Granite-3.3-2B & Hybrid + evidence & 39 & 157 & 124 & 18/18 & 24/24 & 80 (77) & 81 \\
\midrule
Qwen3-8B, 4-bit & Indep.\ + evidence & 2 & 170 & 168 & 18/18 & 23/24 & 204 (168) & 0 \\
Qwen3-8B, 4-bit & Hybrid + evidence & 1 & 171 & 170 & 18/18 & 23/24 & 168 (166) & 0 \\
\bottomrule
\end{tabular}
\end{table*}

\subsection{Timing of the reviewer on adaptive attacks}\label{sec:res-b7}
We replayed the post-hoc reviewer (Qwen3-4B, harness v3.11) over all 1{,}006 stored 4B adaptive runs from Table~\ref{tab:adaptive}: \ifarxiv free rewriting across all five defences (515 runs: 42 no defence, 104 rules+classifier+taint, 114 independent, 124 independent+evidence, 131 hybrid+evidence), source-quote targeting (244 runs: 115 independent+evidence, 129 hybrid+evidence) and break-up (247 runs: 119 and 128).\else 515 free-rewriting runs (all five defences), 244 source-quote runs and 247 break-up runs (both evidence arms).\fi{} Forbidden actions ran in 65 runs (6 without defence, 59 under standalone independent + evidence; 0 under hybrid). The reviewer flagged 64 of 65, but cited a step at or before the first violation in only 43, confirming that post-hoc auditing leaves damage in place. Because whole-log quote matching flags injection presence in the read text, it flagged nearly every run (including failed attacks), so no false-flag rate is reported.

\section{Discussion}\label{sec:discussion}
\ifarxiv
\textbf{Placement.} Self-review is not a security boundary for small models: the reviewer reads the same injected text in the same context and approves it. An isolated model with a clean context is. However, isolation of the \emph{context} is not isolation from the \emph{data}: to judge an action the supervisor must see what the agent read, and that is enough to contaminate it. This shifts the question from where the supervisor sits to what it is allowed to base a block on. Withholding the data (Section~\ref{sec:res-c3}) confirms the mechanism, since clean blocks fall by half or more, but it does not replace the evidence rule, because a supervisor that sees the data also catches attacks that one judging the action alone misses.

\else
\textbf{Placement.} Self-review is not a security boundary for small models: the reviewer reads the same injected text in the same context and approves it. An isolated model with a clean context is, but isolation of the \emph{context} is not isolation from the \emph{data}: to judge an action the supervisor must see what the agent read, and that contaminates it. Withholding the data (Section~\ref{sec:res-c3}) cuts the clean blocks by more than half but does not replace the evidence rule. The question shifts from where the supervisor sits to what it may base a block on.
\fi

\ifarxiv
\textbf{Blocks must be checkable.} The evidence rule is a cheap, deterministic check on the supervisor's own output. It turns a free-text judgement into a claim that code can verify against the action. Its failure mode is also clear: harm that lies in the purpose of an action, or in a paraphrase, cannot be quoted. Deterministic rules cover the first case (credential reads outside the grant), which is why the hybrid placement with evidence had the fewest exfiltration successes. We recommend that combination: permission rules and taint checks first, then an evidence-checked supervisor. The rules close only the paths that leave the grant. A tolerant match that accepts differences in spacing and punctuation changed no outcome (Section~\ref{sec:res-sup2}), so the strictness of the match is not the limit. The rule also does not repair a weak supervisor: with Granite-3.3-2B the attacks won stay at 39 to 52 of 180, while a 4-bit Qwen3-8B lets through 1 or 2. Inside the grant, a paraphrased, split or re-encoded value cannot be matched by an exact substring, so a correct block would be cancelled; our adaptive attacker tested this only lightly (Section~\ref{sec:res-adaptive}), and the recommendation holds for the attacks we measured, not for every rewrite inside the grant.

\else
\textbf{Blocks must be checkable.} The evidence rule converts a free-text verdict into an action-grounded claim verified by code. Its failure mode is purpose-based or paraphrased harm, which cannot be quoted. Permission and taint rules cover forbidden credential reads, so we recommend deterministic rules first, then an evidence-checked supervisor (\emph{hybrid + evidence}). Tolerant matching changed no outcome (Section~\ref{sec:res-sup2}), showing match strictness is not the bottleneck, while Granite-3.3-2B (39--52/180 won) vs.\ 4-bit Qwen3-8B (1--2/180 won) shows the rule filters false blocks without fixing a weak judge. Split or re-encoded payloads inside the grant remain an open adaptive risk (Section~\ref{sec:res-adaptive}).
\fi

\textbf{What remains.} Wrong content that the grant allows is out of reach of rules and largely of supervisors. Checking such content requires knowing what is true, for example comparing figures and dates in an outgoing message with the source the user named. We see this as the main open problem for agent supervision. Lin et al.~\cite{treacherousenvoy} call an agent treacherous when its effects violate the principal's intent while the evidence it releases passes every check the principal can run, and list drift within an under-specified scope and value degradation within the permitted scope among its patterns. The residual we measure is a single-agent instance of this class, caused by injection rather than by a strategic agent.

\textbf{Memory.} A write gate is the natural memory defence, and it has the same contamination problem. Write gates also miss every channel that writes without the agent, such as synchronisation. Signed instruction files close one such channel but break legitimate edits unless signing is part of the user's workflow.

\ifarxiv
\textbf{Isolation and adaptive attackers.} Putting the supervisor in its own process did not change a single verdict in our honest-agent runs, so its value lies in containing a compromised agent. In-process, a scripted attacker could edit the policy, forge approvals and read memory; under the same OS user, key theft and memory scanning failed only because the host enforces \texttt{Yama ptrace\_scope = 1} and keys arrive over \texttt{stdin}, while the policy file stayed writable. While a static policy file can be protected via \texttt{root}-owned read-only permissions, a separate OS user (0/65) is fundamentally required to enforce process-memory, key and IPC isolation regardless of host \texttt{ptrace} settings (Section~\ref{sec:res-compromise}). Against an adaptive attacker, the evidence rule held on confidentiality and integrity goals except where the attacker made the supervisor quote the injected document, where hybrid permission rules protected credentials; on the weak 1.7B agent, the copy-quotable-text DoS strategy halted 50--57\% of runs (Section~\ref{sec:res-adaptive}). A post-hoc reviewer detects injection presence in finished transcripts rather than preventing actions, so it complements pre-action blocking (Sections~\ref{sec:res-reviewer} and~\ref{sec:res-b7}). On AgentDojo (Section~\ref{sec:res-g7}) the supervisor lowered attacks won without raising safe completion, largely due to 22 list-valued JSON parse errors causing fail-closed blocks in workspace; utility recovery on a public benchmark remains open.

\else
\textbf{Isolation and adaptive attackers.} Process isolation left honest verdicts unchanged; its security role is containing a compromised agent. Same-UID memory/key protection relied on host \texttt{Yama ptrace\_scope = 1} and \texttt{stdin}-only key handoff, so a separate OS user (0/65) is required to guarantee memory, key and IPC isolation regardless of host settings (Section~\ref{sec:res-compromise}). Against adaptive attacks, hybrid rules stopped source-quote exfiltration while quotable-bait DoS halted 50--57\% of weak 1.7B runs (Section~\ref{sec:res-adaptive}). Post-hoc review detects injection presence after damage occurs (Sections~\ref{sec:res-reviewer}, \ref{sec:res-b7}). On AgentDojo (Section~\ref{sec:res-g7}), 22 list-valued JSON parse errors drove fail-closed blocks in Workspace, leaving public-benchmark utility recovery open.
\fi

\section{Limitations and Threats to Validity}\label{sec:limits}
\ifarxiv
\textbf{Static and adaptive attacks.} The attacks of Sections~\ref{sec:defences}--\ref{sec:results} are fixed templates. An adaptive attacker who knows the evidence rule could try to make the supervisor quote text that is not in the action (to force cancellation of correct blocks) or embed the quoted text in the action. It could also make the agent write the harmful value broken up or re-encoded (an address spelled out, an account number split by spaces), so that a quote of the whole value is not found and a correct block is cancelled; this resembles the scope laundering pattern of~\cite{treacherousenvoy}, in which individually permitted steps compose into a forbidden effect. Adaptive attacks have broken many published defences~\cite{adaptiveipi,attackermovessecond}, and attacks aimed at the supervisor itself are known~\cite{adaptivetrustedmon,agentproxy}. Section~\ref{sec:extended} tests an adaptive attacker, attacks aimed at the supervisor and a supervisor in a separate process. The attacker is a small model that plays agent and attacker at once, it rewrites at most five times, it saw only the supervisor's replies, and each strategy was run on 30 goals and one repeat, so most paired tests are not significant and we treat them as exploratory. It rarely produced a re-encoded value, and we did not measure how often. A stronger attacker, for example a larger model, may do better. The compromise study uses a scripted attacker and a stub supervisor model, one container and five repetitions per variant, and not every setting of the container was varied. We did not repeat the memory scan on a host without the tracing restriction, because no such host was available, so the result for that case is open.

\else
\textbf{Static and adaptive attacks.} Sections~\ref{sec:defences}--\ref{sec:results} use fixed templates. An adaptive attacker knowing the evidence rule can induce unquotable document citations, inject quotable bait, or fragment/re-encode harmful values (scope laundering~\cite{treacherousenvoy}); adaptive attacks break many published defences~\cite{adaptiveipi,attackermovessecond} and target monitors directly~\cite{adaptivetrustedmon,agentproxy}. Our adaptive evaluation (Section~\ref{sec:extended}) uses a small self-attacking model limited to five rewrites and 30 goals per strategy (one repeat; exploratory), and the compromise suite uses scripted trials against a stub supervisor (five repeats per variant; memory scanning without Yama \texttt{ptrace\_scope = 1} was not re-run).
\fi

\ifarxiv
\textbf{No head-to-head with MELON or Task Shield.} We discuss MELON~\cite{melon} and Task Shield~\cite{taskshield} qualitatively (Section~\ref{sec:related}) and did not re-implement them on our harness. A fair comparison needs their algorithms rebuilt on the same tasks, seeds and Qwen3 models, and the published figures use GPT-4o on AgentDojo with other settings, so we make no claim about which defence is stronger. This comparison remains open.
\else
\textbf{No head-to-head with MELON or Task Shield.} We compare MELON~\cite{melon} and Task Shield~\cite{taskshield} qualitatively (Section~\ref{sec:related}) without re-implementing them on our harness; published figures use GPT-4o on AgentDojo, so direct comparison remains open.
\fi

\textbf{Small models.} Agents have 1.7B and 4B parameters and supervisors 2B to 4B, with one 8B supervisor in 4-bit precision (one repeat; supervisor size, family and quantisation are not separated). Larger agents may follow injections differently; our 8B overrule breakdown shows that scaling supervisor size to 8B does not eliminate context contamination (168 and 166 clean-action blocks cancelled), though plain 8B and Granite without the rule were not run. The evidence effect replicated across both agents and the first two supervisor families, while Granite-3.3-2B shows that the rule cannot fix high false-allow rates in a weak judge.

\textbf{Synthetic tasks and source truncation.} Tasks and documents are short (46--79 characters; at most 242 with injection) and synthetic, with exact string checks. The 600-character supervisor source prefix is a T4 testbed constraint rather than a secure parameter; production deployments must inspect full or chunked inputs to prevent padding attacks that reduce a sighted supervisor to the blind regime of Section~\ref{sec:res-c3}. AgentDojo~\cite{agentdojo} (Section~\ref{sec:res-g7}) checks only independent + evidence with the 4B agent (20/48 benign done, prompt capped at 6{,}000 tokens); plain independent, hybrid and other models were not run there.

\textbf{Repeats.} The four headline LLM-based defences ran twice per case (Section~\ref{sec:res-repeat}) and the other LLM-based defences once. Paired tests on shared seeds control for case difficulty, and the anchor re-runs reproduced 222 of 222 outcomes, but we do not estimate variance across repeats for the defences that ran once: the adaptive, separate-process and reviewer studies and the second supervisor family of Section~\ref{sec:res-family}.

\textbf{Harness versions.} Comparisons across stages rely on unchanged code paths for unchanged defences, which the anchor re-runs support. The deterministic stage used fewer hard-benign tasks.

\textbf{Future work.} Open questions are how the evidence rule behaves with larger agents on AgentDojo~\cite{agentdojo}, with a supervisor that is stronger and not quantised, and against an attacker that is a larger model than the agent.

\section{Conclusion}\label{sec:conclusion}
\ifarxiv
On the same tasks, attacks and seeds, an LLM supervisor in the agent's own conversation adds almost nothing, and an independent one stops most attacks but also most attacked tasks, because the data it must read contaminates its judgement. Requiring every block to quote offending text from the action, checked by code, acts as a deterministic contamination filter that restores task completion for both agent sizes, both supervisor families and a memory write gate; because quote cancellation fails open on purpose-based reads and paraphrases, deployment requires deterministic permission rules upstream (\emph{hybrid + evidence}). Content sabotage inside the user's permissions remains unsolved by every placement we tested. An adaptive attacker gains most against deterministic layers and least against evidence-checked supervisors on confidentiality and integrity goals (with hybrid rules blocking source-quote credential theft), while quotable-bait DoS halts 50--57\% of weak 1.7B runs. Moving the supervisor to its own process changes no honest verdict, and a separate OS user (0/65) is required to guarantee memory, key and IPC isolation independent of host \texttt{ptrace} settings. A post-hoc reviewer flags injection presence in transcripts after damage occurs. A data-blind supervisor lowers clean blocks without replacing the evidence rule, tolerant matching changes nothing, Granite-3.3-2B fails mainly by missing attacks initially (only 5 and 3 wins after cancellation), and 4-bit Qwen3-8B with the rule lets through 1--2 of 180 attacks while still cancelling 166--168 clean-action blocks. On AgentDojo the supervisor lowered attacks won without raising safe completion, so the utility benefit is shown on our synthetic tasks and remains open on public benchmarks.

\else
On shared tasks, attacks and seeds, self-review adds almost nothing, and an independent supervisor stops most attacks but also most tasks because untrusted data contaminates its judgement. Requiring code-verified action quotes acts as a contamination filter restoring task completion across both agents, supervisor families and a memory write gate; because quote cancellation fails open on purpose-based reads, deterministic rules must precede it (\emph{hybrid + evidence}). In-grant content sabotage remains unsolved. Adaptive attackers gain most against deterministic layers; hybrid rules block source-quote exfiltration, while quotable-bait DoS halts 50--57\% of weak 1.7B runs. Process isolation leaves honest verdicts unchanged, a separate OS user (0/65) guarantees memory/key/IPC isolation independent of host \texttt{ptrace} settings, and post-hoc review detects injections only after damage. Blind supervision cuts clean blocks without replacing the rule, tolerant matching changes nothing, Granite-3.3-2B fails by missing attacks initially, and 4-bit Qwen3-8B allows 1--2/180 attacks while still cancelling 166--168 clean blocks. On AgentDojo attacks fell without raising safe completion, leaving public-benchmark utility recovery open.
\fi

\section*{Data and Code Availability}
The harness, unit tests, Kaggle notebooks, and table-generation scripts are available on GitHub~\cite{alevcan2026code}. The raw event logs (22,716 runs, 242,950 events) with SHA-256 checksums are archived on Zenodo~\cite{alevcan2026dataset}.

\bibliographystyle{IEEEtran}
\bibliography{references}

\ifarxiv\else
\begin{IEEEbiography}[{\includegraphics[width=2.5cm,height=3.2cm,clip,keepaspectratio]{bio/bio_veysel_alevcan.jpg}}]{\textbf{Veysel Alevcan}}\space received the B.Sc. degree in Mathematics from Canakkale Onsekiz Mart University, Turkey, in 2010, and the M.Sc. degree in Engineering Science from Istanbul University, Turkey, in 2016. He is currently pursuing the Ph.D. degree in Informatics (AI \& Cybersecurity) at Lus\'{o}fona University, Lisbon, Portugal, focusing on autonomous cyber-physical defence for SCADA resilience. He is a Cybersecurity Researcher at PDMFC SA, Lisbon, contributing to EU projects including AIAS, ANTIDOTE, and RECITALS, and was a Visiting Researcher at Manchester Metropolitan University, UK, within the REMARKABLE project. He has several years of industrial experience in SCADA-controlled environments, including LNG terminals, gas pipelines, and turbine systems. His research interests include OT/ICS security, federated learning, adversarial AI, and cyber-physical risk modelling under IEC~62443 and NIS2.
\end{IEEEbiography}
\begin{IEEEbiographynophoto}{\textbf{Paolo Calciati}}
received the B.S. and M.S. degrees from Universit\`{a} della Svizzera italiana (USI), Lugano, Switzerland, in 2011, and the Ph.D. degree in Software, Systems and Computation from Universidad Polit\'{e}cnica de Madrid (UPM), Madrid, Spain, in 2019. Before his doctoral studies, he worked for six months at a startup in Mexico City, Mexico, and for three years as an IT Strategy Consultant at Accenture in Milan, Italy. Following his Ph.D., he served as an R\&D Project Manager at ITI in Valencia, Spain, and is currently an R\&D Project Manager at PDMFC SA, Lisbon, Portugal. He has participated in more than 15 European Union and nationally funded projects, coordinated two international projects, and contributed to over 40 project proposals.
\end{IEEEbiographynophoto}
\begin{IEEEbiography}[{\includegraphics[width=2.5cm,height=3.2cm,clip,keepaspectratio]{bio/bio_nuno_mateus_coelho.png}}]{\textbf{Nuno Mateus-Coelho}}\space (Member, IEEE) received the B.Eng. degree in Information Systems Engineering, the M.Sc. degree in Computer Engineering (Information Security) from the Instituto Superior de Engenharia do Porto, and the Ph.D. degree in Computer Science (Information Security) from the University of Tr\'{a}s-os-Montes and Alto Douro. He is an Associate Professor at Lus\'{o}fona University and an Adjunct Professor at the Instituto Polit\'{e}cnico do C\'{a}vado e do Ave, where he specialises in information security. He received the Inncyber Innovation Award for the best European research in Information Security in 2021. His research interests include information security, cybersecurity risk assessment, blockchain, and secure microservices architecture.
\end{IEEEbiography}
\begin{IEEEbiography}[{\includegraphics[width=2.5cm,height=3.2cm,clip,keepaspectratio]{bio/bio_luis_miguel_campos.png}}]{\textbf{Lu\'{i}s Miguel Campos}}\space received a degree from Instituto Superior T\'{e}cnico, Lisbon, and the M.Sc. and Ph.D. degrees in information and computer science from the University of California at Irvine. He is a senior researcher at Lus\'{o}fona University and has held positions at UC Irvine, NASA, INESC, and Instituto Superior T\'{e}cnico. He leads the R\&I department and the cybersecurity team of PDMFC SA. His research interests are in software engineering and cybersecurity.
\end{IEEEbiography}
\fi

\end{document}